\documentclass[twocolumn]{aastex701}
\usepackage{amsmath}
\usepackage{booktabs}
\usepackage{adjustbox}
\usepackage{xcolor}
\newif\ifshowrevisions
\showrevisionsfalse
\DeclareRobustCommand{\rev}[1]{\ifshowrevisions\textcolor{red}{#1}\else#1\fi}
\providecommand{\kms}{km\,s$^{-1}$}
\providecommand{\ch}{$\mathrm{CH_3CN}$}
\providecommand{\so}{$\mathrm{SO_2}$}
\providecommand\aap{A\&A}

\providecommand\ao{Appl. Opt.}

\providecommand\apjl{ApJ}
\providecommand\apjs{ApJS}

\begin{document}
\shorttitle{A runaway massive star in G301}
\shortauthors{Komesh et al.}
\title{A runaway massive star paving its way through its parent cloud after an explosive event}

\author{Toktarkhan Komesh}
\altaffiliation{Corresponding author.}
\email[show]{toktarkhan.komesh@nu.edu.kz}
\affiliation{Energetic Cosmos Laboratory, Nazarbayev University, Astana 010000, Kazakhstan}
\affiliation{State Key Laboratory of Radio Astronomy and Technology, Xinjiang Astronomical Observatory, CAS, 150 Science 1Street, Urumqi, Xinjiang, 830011, China}
\affiliation{Institute of Experimental and Theoretical Physics, Farabi University, Almaty 050040, Kazakhstan}

\author{Andrey M. Sobolev}
\altaffiliation{Corresponding author.}
\email[show]{andrej.sobolev@urfu.ru}
\affiliation{State Key Laboratory of Radio Astronomy and Technology, Xinjiang Astronomical Observatory, CAS, 150 Science 1Street, Urumqi, Xinjiang, 830011, China}
\affiliation{Astronomical Observatory, Ural Federal University, 19 Mira Street, Ekaterinburg, 620002, Russia}

\author{Sergey Yu. Parfenov}
\email{} 
\affiliation{Astronomical Observatory, Ural Federal University, 19 Mira Street, Ekaterinburg, 620002, Russia}

\author{Dominique M.-A. Meyer}
\email{} 
\affiliation{Institute of Space Sciences (ICE, CSIC), Campus UAB, Carrer de Can Magrans s/n, Barcelona, 08193, Spain}

\author{Guido Garay}
\email{} 
\affiliation{Departamento de Astronomía, Universidad de Chile, 1515 Camino del Observatorio, Las Condes, Santiago, Chile}
\affiliation{Chinese Academy of Sciences South America Center for Astronomy, National Astronomical Observatories, Chinese Academy of Sciences, Beijing, 100101, People’s Republic of China}

\author{Jarken Esimbek}
\email{} 
\affiliation{State Key Laboratory of Radio Astronomy and Technology, Xinjiang Astronomical Observatory, CAS, 150 Science 1Street, Urumqi, Xinjiang, 830011, China}

\author{Zhandos Assembay}
\email{} 
\affiliation{Shanghai Astronomical Observatory, Chinese Academy of Sciences, 80 Nandan Road, Shanghai, 200030, PR China}
\affiliation{University of Chinese Academy of Sciences, Beijing, 100049, PR China}

\author{Maxim Voronkov}
\email{} 
\affiliation{CSIRO Space \& Astronomy, PO Box 76, Epping, NSW 1710, Australia}

\author{Aruzhan Omar}
\email{} 
\affiliation{Institute of Experimental and Theoretical Physics, Farabi University, Almaty 050040, Kazakhstan}

\author{Dmitry A. Ladeyschikov}
\email{} 
\affiliation{Astronomical Observatory, Ural Federal University, 19 Mira Street, Ekaterinburg, 620002, Russia}

\author{Andr\'es E. Guzm\'an}
\email{} 
\affiliation{Joint Alma Observatory (JAO), Alonso de Córdova 3107, Vitacura, Santiago, Chile}

\author{Tie Liu}
\email{} 
\affiliation{Shanghai Astronomical Observatory, Chinese Academy of Sciences, 80 Nandan Road, Shanghai, 200030, PR China}

\author{Dilda Berdikhan}
\email{} 
\affiliation{Energetic Cosmos Laboratory, Nazarbayev University, Astana 010000, Kazakhstan}

\author{Ernazar Abdikamalov}
\email{} 
\affiliation{Energetic Cosmos Laboratory, Nazarbayev University, Astana 010000, Kazakhstan}
\affiliation{Department of Physics, Nazarbayev University, 53 Kabanbay batyr Ave., Astana, 010000, Kazakhstan}

\begin{abstract}
\rev{Runaway stars and stellar explosions within molecular clouds have attracted attention for decades, but the connection between them has remained largely indirect.} Here we present the first direct evidence of a runaway massive star moving away from 
an explosion center through the cloud where the event took place. 
Using ALMA Band~6 observations we probe the
kinematics and physical conditions of the ionized and molecular gas associated with ultracompact \ion{H}{2} regions
G301.1364--00.2249A and G301.1364--00.2249B, hereafter
G301A and G301B, respectively. The H29$\alpha$ spectrum of G301A contains two velocity components,
suggesting that part of the ionized gas moves with the star while another
component remains more closely coupled to the ambient medium.
CH$_3$CN emission shows arc-like structures and enhanced velocity dispersion
along the inferred trajectory, consistent with bow-shock-driven disturbance as
the star propagates through inhomogeneous dense gas.
The peaks of all detected \rev{radio recombination lines} toward G301A are substantially
blueshifted from the molecular-cloud velocity and shift systematically toward
bluer velocities with decreasing principal quantum number, consistent with a
kinematically structured \ion{H}{2} region.
%
The projected geometry and inferred velocities of G301A and G301B indicate that runaway stars ionizing them were ejected 
during the same explosive event. G301A and G301B thus exemplify two possible fates of recently-ejected runaway massive stars: 
escaping from their natal cloud or \rev{carving their way through them} profoundly reshaping the dense surrounding gas. 
\end{abstract}
\section{Introduction}
Runaway massive stars constitute a significant fraction ($\simeq 30\%$) of high-mass stars that are dynamically ejected from their birth sites through gravitational interactions or dynamical instabilities in massive stellar 
systems \citep{Carretero_2023,Batzofin_aa_2025}. These stars provide valuable insights into 
the dynamics of young stellar clusters, stellar mergers and the 
aftermath of energetic disruption events. They typically reach supersonic velocities exceeding 30~\kms, often escaping the gravitational influence of their parent star cluster and/or stellar system. 
In dense stellar environments, runaway massive stars can be effectively "catapulted" out of their birth clusters through strong gravitational interactions, analogous 
to a gravitational slingshot \citep{Gvaramadze2008,Gvaramadze2011b}. Their close relatives,  the so-called walkaway massive stars travel at lower velocities ($<$30~\kms) and tend to remain closer to their birthplaces, while still exhibiting clear signatures of ejection mechanisms \citep[e.g.,][]{Blaauw1956,Blaauw1961}.

Several physical mechanisms produce runaway massive stars. The main one is the dynamical disruption of a non-hierarchical multiple-star system, in which strong gravitational interactions lead to the violent ejection of one or more stellar components \citep{Poveda1967,Gvaramadze2011,Renzo2019}. Alternatively, runaway stars may originate from binary systems disrupted by supernova explosions, whose feedback unbinds the system and can eject stars at various speeds, including supersonic velocities \citep{Blaauw1961,Renzo2019}. A third mechanism involves the serendipitous many-body encounter of several massive stars, where their dynamical interaction permits one of the components, often the most massive star, to escape their common gravitational potential well \citep{Gvaramadze2013}. Observational evidence, such as runaway stars associated with star-forming regions and sailing away from young stellar clusters, supports these scenarios  \citep{Dincel2015}. 

Many OB-type runaway massive stars are observed, indicating that they are still in their main-sequence phase of stellar evolution \citep{Kobulnicky_apjs_2016,acreman_mnras_2016,kobulnicky_aj_2017,povich_apj_2008}. As they move through their surroundings, their strong stellar 
winds and ionizing radiation shape their circumstellar medium 
as bow shocks \citep{meyer_mnras_2014,meyer_mnras_2016} and compact 
\ion{H}{2} regions which trace the interaction of their feedback with the ambient medium.

Recently \citet{Zapata2023} reported an energetic explosive outflow towards the luminous star-forming region IRAS 12326--6245, located at a distance of 2.03 kpc \citep{Duronea2021}. They estimated that the outflow has a kinematic age of approximately 700 years and that the energy released is on the order of $10^{48}$ ergs. Radio continuum observations with high angular resolution show that this star-forming region hosts the ultracompact H{\sc ii} regions G301.1364--00.2249A and G301.1364--00.2249B \citep{Walsh1998}, located $1.3\arcsec$ south and $6.5\arcsec$ north of the center of the explosion, hereafter referred to as UC H{\sc ii} regions G301A and G301B, respectively. Furthermore, \citet{Henning2000} showed from mid-infrared observations that these UC H{\sc ii} regions are members of a deeply embedded proto-Trapezium system surrounded by a cluster of near-infrared sources. The close spatial association of the explosive outflow with this young multiple stellar system suggests a common physical origin. We interpret the explosive event as the dynamical disruption of a massive multiple stellar system. In this scenario, the progenitor underwent dynamical decay, possibly involving a stellar merger, triggering a violent event that ejected both stars and gas at high velocities and producing runaway objects.

In this paper, we present evidence that G301A is a runaway massive star surrounded by an ultracompact \ion{H}{2} region. The morphology and kinematics are consistent with G301A propagating through its dense natal environment and perturbing the gas with a stellar-wind bow shock, although alternative origins of the observed velocity dispersion must also be considered \citep{meyer_mnras_2020}. G301B, located on the opposite side of the explosion center, may be another runaway massive star associated with the same explosion event, but the present data do not provide equally clear evidence for its interaction with molecular gas.

\section{Observations and Analysis}
We use ALMA Band~6 observations of IRAS~12326--6245 to trace the
ionized gas with the H29$\alpha$ recombination line and the molecular
gas with the CH$_3$CN $J=14\rightarrow13$ ladder. We complement these
observations with 3-mm Band~3 data from the ATOMS survey
\citep{2020MNRAS.496.2790L,2021MNRAS.505.2801L} and 1.3-mm Band~6
data from the QUARKS survey \citep{2024RAA....24b5009L}. The ATOMS data
provide the H40$\alpha$ and H50$\beta$ spectra, and the QUARKS data
provide the H30$\alpha$ spectrum. Together with H29$\alpha$, these
transitions allow us to compare the ionized-gas velocity profiles
toward G301A and G301B. Both surveys combine ALMA 12-m and Atacama
Compact Array data. We also use continuum measurements from both
surveys, together with our ALMA Band~6 and ATCA measurements, to
construct the radio-to-millimetre spectral energy distributions of
the two sources. Appendix~\ref{sec:methods} describes the observing
setups, data reduction and analysis.

\section{Results}\label{Results}
\subsection{Ionized-gas kinematics toward G301A and G301B}

\begin{figure*}[tbp]
\centering
\includegraphics[width=\textwidth]{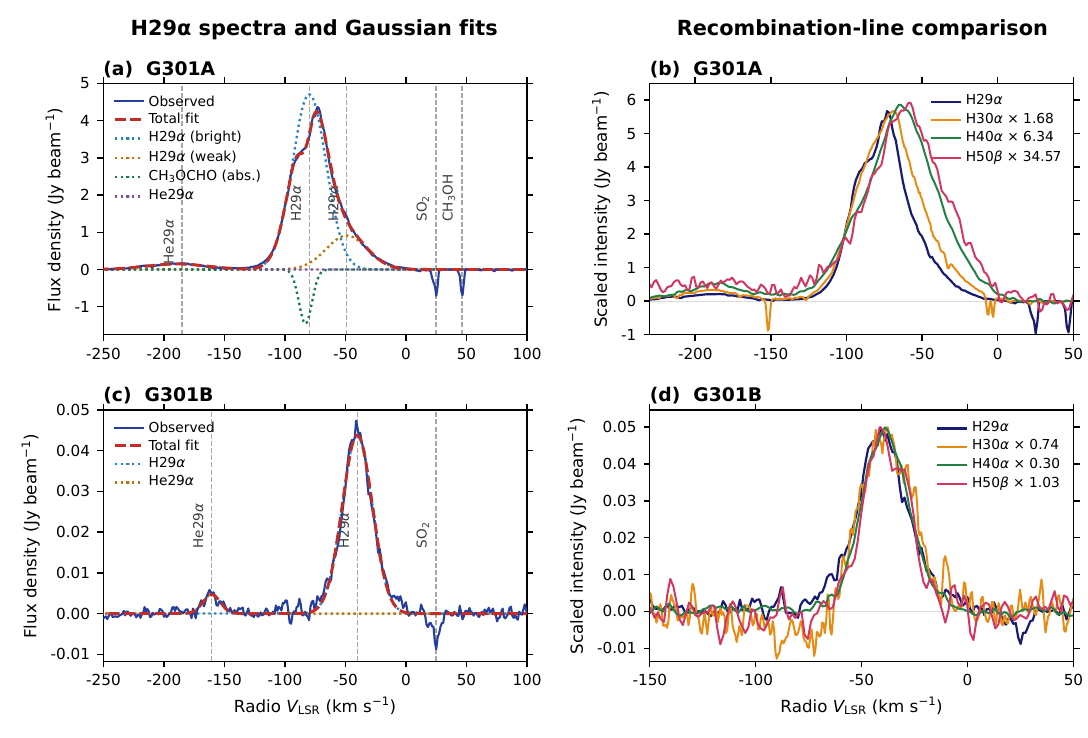}
\caption{\rev{Radio recombination-line spectra toward G301A (top) and G301B (bottom).
Panels (a) and (c) show the H29$\alpha$ spectra at the continuum peaks and their Gaussian decompositions.
The narrow negative component in (a) marks the candidate CH$_3$OCHO absorption feature. Re-referencing its centroid to the CH$_3$OCHO rest frequency gives $V_{\rm LSR}=-39.71\pm0.23~\mathrm{km\,s^{-1}}$.
Panels (b) and (d) compare H29$\alpha$, H30$\alpha$, H40$\alpha$ and H50$\beta$ at the two source positions. The latter three transitions are scaled relative to H29$\alpha$ to compare the profile shapes. The horizontal axes use the radio $V_{\rm LSR}$ convention.}}
\label{fig:Spectra}
\end{figure*}

\rev{Panels (a) and (c) of Figure~\ref{fig:Spectra} show the H29$\alpha$ recombination-line spectra toward the continuum peaks of G301A and G301B, respectively.} The G301A profile is complex and contains a narrow absorption feature at a frequency consistent with the CH$_3$OCHO transition at a rest frequency of 256.338995~GHz. We include this feature as a nuisance absorption component in the phenomenological fit. Re-referencing the fitted centroid to the CH$_3$OCHO rest frequency gives $V_{\rm LSR}=-39.71\pm0.23~\mathrm{km\,s^{-1}}$, in excellent agreement with the ambient molecular-gas velocity of $-39.6~\mathrm{km\,s^{-1}}$ reported by \citet{Zhang2023}. Although treated as a nuisance component in the RRL decomposition, this agreement provides an independent consistency check on the adopted systemic velocity. After accounting for the absorption, the remaining emission profile requires a bright Gaussian component centered at $-79.8\pm0.7~\mathrm{km\,s^{-1}}$ and a weaker component centered at $-48.6\pm4.3~\mathrm{km\,s^{-1}}$. Relative to the adopted systemic velocity, these components are blueshifted by approximately 40 and 9~$\mathrm{km\,s^{-1}}$, respectively.

An interesting comparison is provided by the ground-state OH maser emission toward G301, which spans $V_{\rm LSR}\simeq-64$ to $-33~\mathrm{km\,s^{-1}}$ \citep{CaswellHaynes1987,Caswell1998}. Although the most blueshifted OH component was not recovered in the later ATCA observations, a feature near $-50~\mathrm{km\,s^{-1}}$ was detected at a position within approximately $1^{\prime\prime}$ of G301A. Its velocity is comparable to that of the weaker H29$\alpha$ component at $-48.6\pm4.3~\mathrm{km\,s^{-1}}$. This positional and kinematic correspondence is suggestive, but does not by itself establish a physical association because the OH maser and RRL emission trace different gas components.

One interpretation is that the more blueshifted component traces ionized gas moving with, or accelerated by, the star, whereas the weaker component traces gas that remains closer to the cloud velocity. A stellar-wind bow shock can produce such a multi-component velocity field \citep{vanBure1992}. In this interpretation, the compact bright head traces compressed ionized gas and the elongated emission traces material in the downstream wake. The recombination-line component, however, doesn't need to match the stellar velocity exactly because optical-depth effects, maser amplification and unresolved structure may alter their centroids (\rev{Appendix}~\ref{sec:rrl}).

By contrast, the G301B profile is well described by a single Gaussian centered at $-40.17 \pm 0.15$ km s$^{-1}$, close to the ambient velocity, with a linewidth of $29.37 \pm 0.30$ km s$^{-1}$. This result shows that the ionized gas around G301B is not significantly displaced from the systemic velocity, 
probably because this star does not produce strong enough ionized stellar wind.

\subsection{A runaway massive star interacting with dense gas}

\begin{figure}[tbp]
\centering
\includegraphics[width=\linewidth]{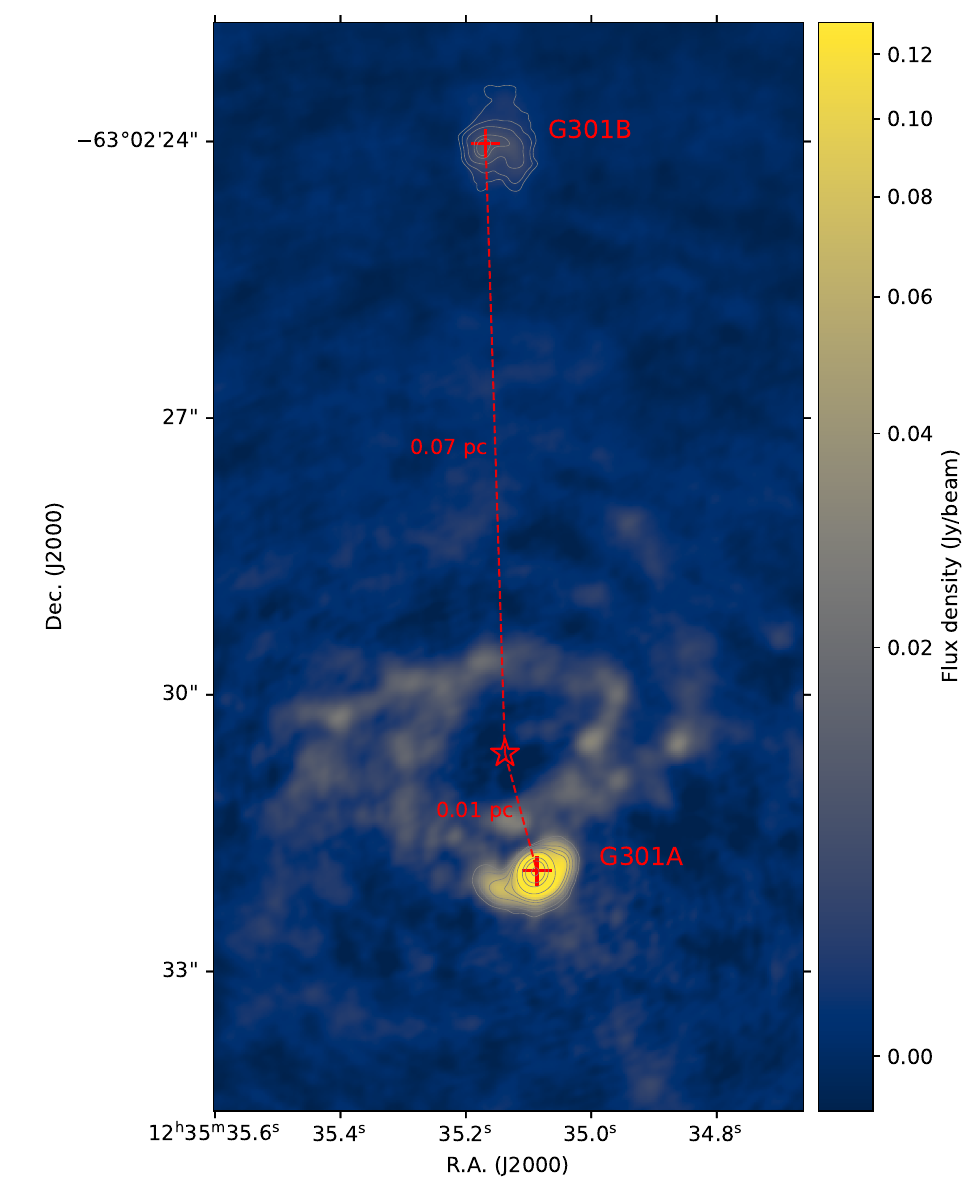}
\caption{ALMA Band 6 continuum map of the region, displayed in logarithmic scale. Contours show the integrated intensity (moment-0) of the H29$\alpha$ recombination line. For G301A, the emission is integrated over velocities from -125 to -6 km s$^{-1}$, while for G301B the integration range is -85 to 0 km s$^{-1}$. Contour levels correspond to selected fractions of the peak integrated intensity in each core. For G301A, the contours are set at 0.5\%, 1\%, 2\%, 3\%, 4\%, 10\%, 30\%, 50\%, and 90\% of the maximum integrated intensity, while for G301B they are at 20\%, 30\%, 50\%, 80\%, and 90\% of the maximum integrated intensity. The red star marks the explosion center proposed by \citet{Zapata2023}, and red crosses mark G301A and G301B ultracompact \ion{H}{2} regions. Red dashed lines connect each core to the assumed explosion center; annotated values give the projected distances in parsecs, computed for a source distance of 2.03 kpc.}
\label{fig:coreAB}
\end{figure}

The location of G301A, approximately at a projected distance of 2,750 au \rev{from the explosion center} \citep{Zapata2023}, together with its velocity, \rev{makes it a strong runaway-star candidate} (Fig.~\ref{fig:coreAB}). We probe its interaction with the natal cloud by examining whether the molecular gas near the projected trajectory shows localized kinematic and thermal perturbations.

\begin{figure*}[tbp]
\centering
\includegraphics[width=\textwidth,height=0.79\textheight,keepaspectratio]{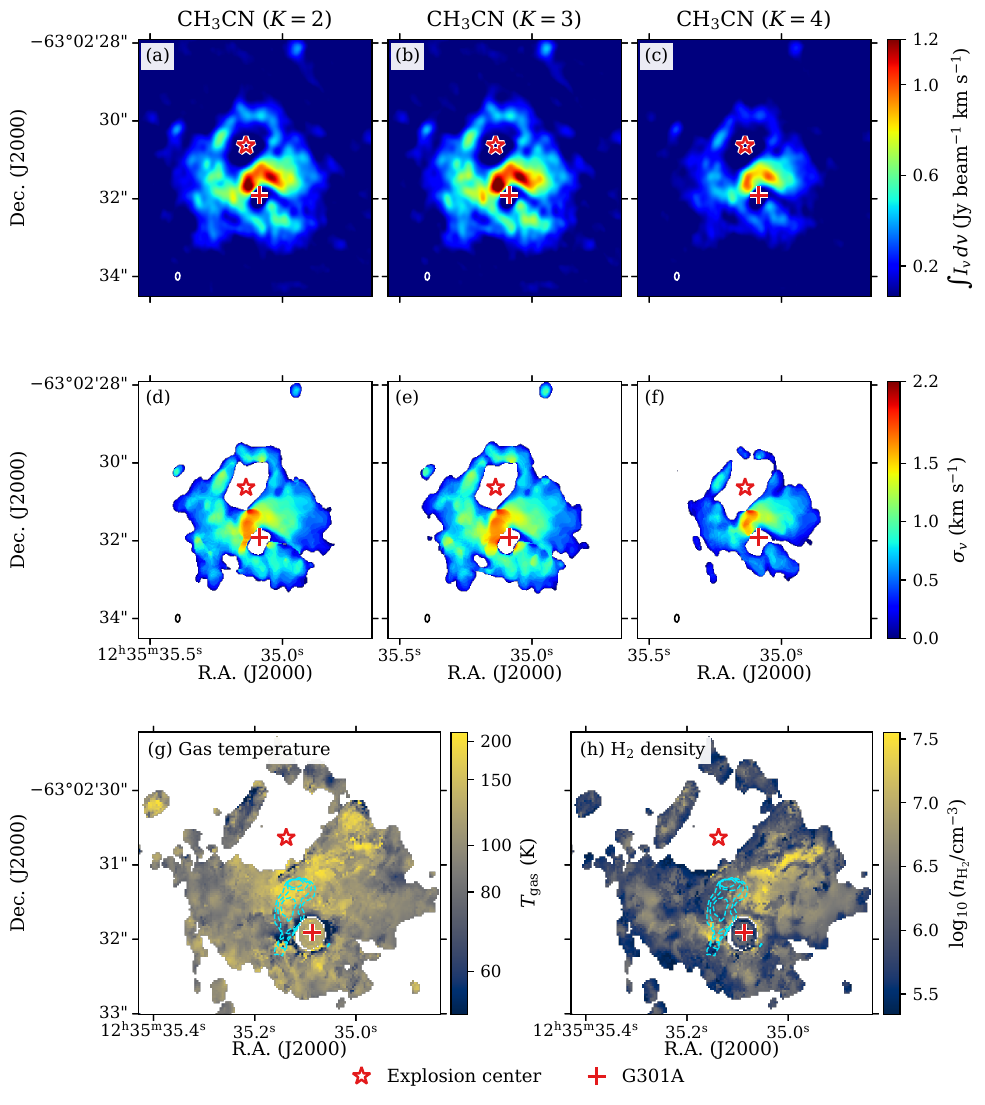}
\caption{\rev{Molecular-gas kinematics and physical conditions toward G301A.
Panels (a)--(c) show velocity-integrated CH$_3$CN ($J=14\rightarrow13$) intensity for $K=2$, 3 and 4. Panels (d)--(f) show the corresponding velocity dispersions $\sigma_v$, the square root of the second central moment. Panels (g) and (h) show gas temperature and H$_2$ number density, respectively, with density on a logarithmic scale. Cyan contours trace the $K=2$ velocity dispersion at 1.41, 1.55, 1.67 and 1.79~$\mathrm{km\,s^{-1}}$. The red star and plus sign mark the proposed explosion center and G301A, respectively. The full moment-map set, including centroid velocities and the $K=6$ transition, is shown in Figure~\ref{fig:ch3cn_full}.}}
\label{fig:ch3cn}
\end{figure*}

\rev{Figure~\ref{fig:ch3cn}(a)--(f) shows the CH$_3$CN ($J=14\rightarrow13$) integrated intensity and velocity dispersion for $K=2$, 3 and 4. Figure~\ref{fig:ch3cn_full} shows the full moment maps, including $K=6$.}
The moment-0 (velocity-integrated intensity) maps reveal arc-like structures flanking the proposed trajectory of G301A, consistent with turbulent waves that develop downstream of a bow shock. In a bow shock configuration, the leading shock front is followed by lateral turbulent wakes, where the gas becomes strongly mixed and compressed. These turbulent wakes are expected to show enhanced emission  in the regions where stellar motion affects denser pockets of ambient material. This is consistent with our observations: locations of intensified moment-0 emission coincide with the expected zones of post-shock compression.

The moment-1 maps \rev{(Figure~\ref{fig:ch3cn_full})} remain predominantly close to the systemic velocity of the
molecular cloud and therefore do not show coherent bulk acceleration of the
CH$_3$CN-emitting gas along the line of sight. This does not necessarily
contradict localized shock-driven disturbance. Moment-1 is an
intensity-weighted centroid and can remain near the systemic velocity when
unresolved red- and blue-shifted motions are approximately symmetric, when the
interaction occurs mainly in the plane of the sky, or when emission from
relatively quiescent material dominates the line profile.

The moment-2 (velocity-dispersion) maps further reinforce this interpretation. Linewidths are markedly broader in the same lateral regions traced in moment-0, indicating strong turbulent motions induced by the star’s passage. Interestingly, the western side shows a smaller velocity dispersion than the eastern side, suggesting that the gas there is denser and therefore more resistant to being accelerated and “stirred” by the shock. In contrast, turbulence is easier to amplify in regions of lower density, where chaotic motions can develop more efficiently. The fact that we observe turbulence on both sides of the trajectory is a natural consequence of the ambient medium being highly inhomogeneous: the star interacts differently with regions of varying density as it moves. Taken together, the observed enhancements in moment-0 and the pronounced lateral broadening in moment-2 provide compelling evidence that G301A has generated bow-shock-driven turbulent wakes along its trajectory through the core. These features are fully consistent with expectations for a runaway massive star propagating through non-uniform dense molecular gas.

\rev{Figure~\ref{fig:ch3cn}(g,h) shows the spatial distributions of the derived gas temperature ($T_{\rm gas}$) and molecular hydrogen density ($n_{\rm H_2}$)} toward IRAS 12326-6245, overlaid with contours of the velocity dispersion of the molecular gas as observed in the CH$_3$CN ($K=2$) line. The images show a spatial correlation between the thermodynamic and kinematic properties of the gas: regions of enhanced velocity dispersion coincide with higher gas temperatures and relatively lower densities. Conversely, denser regions exhibit both lower temperatures and reduced turbulence.

Such a trend is naturally expected in environments influenced by stellar motion through the surrounding medium. As the runaway star interacts with the ambient molecular gas, shocks and dynamical compression can locally heat the gas and increase turbulent motions, particularly in lower-density regions where the gas can be more easily accelerated. In contrast, the densest parts of the core appear more dynamically quiescent and remain comparatively cooler.

Concerning the UC \ion{H}{2} region G301B, it is located on the opposite side of the explosion center
from G301A, and a straight line connecting G301A and G301B passes close to the
inferred explosion center (Fig.~\ref{fig:coreAB}). This projected alignment is consistent with, but does not by itself establish, an origin in the same explosion event.
If the star exciting G301B is a runaway star originating from the explosive event, its projected distance in the plane of the sky from the explosion center, of 0.064 pc (6.5$\arcsec$),  implies a tangential velocity of $\sim91~\mathrm{km\,s^{-1}}$ (see Section \ref{sec:velocities}). On the other hand, its radial velocity of $-40.17\pm0.15~\mathrm{km\,s^{-1}}$, determined from the H29$\alpha$ hydrogen recombination line, lying close to that of the ambient gas of $-39.6$ km s$^{-1}$ \citep{Zhang2023}, is consistent with the star moving roughly along the plane of the sky.  G301B does not show considerable emission in molecular lines tracing dense gas. With little dense gas to compress, shock or heat, the characteristic turbulent structures visible around G301A cannot form or are too faint to detect. 
In addition, since the Lyman-continuum photon rate of the star exciting G301B is about 20 times lower than that of the star exciting G301A,  its stellar wind is considerably less powerful and may be insufficient to drive a strong ionized cavity or a pronounced bow shock. Most likely, the G301B ionized region represents a simple photoionization zone rather than a dynamically compressed, shock-driven structure. 

\begin{figure*}[tbp]
\centering
\includegraphics[width=0.77\linewidth]{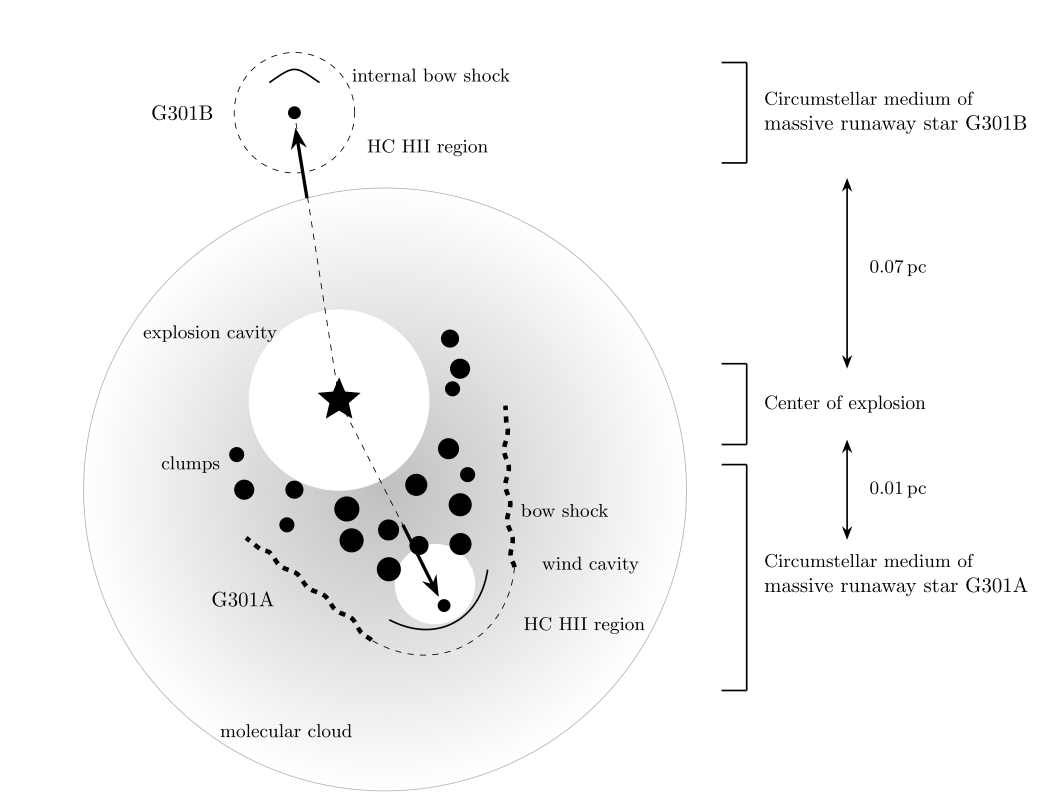}
\caption{
Sketch of the star-forming region IRAS~12326--6245, hosting two runaway massive 
stars G301A and G301B. By its supersonic motion and 
strong feedback, the very massive star G301A shapes the internal 
morphology of its parent cloud. 
}
\label{fig:sketch}
\end{figure*}

The contrasting environments of G301A and G301B offer a coherent interpretation of their different molecular signatures (Fig.~\ref{fig:sketch}). More broadly, G301A suggests that a runaway massive star can deposit momentum and heat locally within a dense natal cloud, linking the dynamics of young multiple systems to small-scale molecular-cloud feedback.

\subsection{Kinematic constraints on the runaway nature of G301A and G301B}
\label{sec:velocities}

The projected positions of G301A and G301B provide an estimate of their
plane-of-sky velocities under the assumption that both stars originated from
the explosive event identified by \citet{Zapata2023}. Adopting the estimated
kinematic age of $\sim700$~yr, their projected separations from the explosion
center imply tangential velocities of $\sim19~\mathrm{km\,s^{-1}}$ for G301A
and $\sim91~\mathrm{km\,s^{-1}}$ for G301B. These velocities are conditional
on the inferred location and age of the explosive event and should therefore
be regarded as kinematic estimates rather than direct proper-motion
measurements.

The H29$\alpha$ spectrum provides an additional constraint on the motion of
G301A along the line of sight. Its profile contains a bright component centered
at $-79.8\pm0.7~\mathrm{km\,s^{-1}}$ and a weaker component centered at
$-48.6\pm4.3~\mathrm{km\,s^{-1}}$. Under the bow-shock interpretation, the
bright, strongly blueshifted component traces ionized gas comoving with, or
accelerated by, the runaway star, whereas the weaker component traces ionized
gas that remains more closely coupled to the ambient molecular material. The
velocity separation between these components is
$\sim31~\mathrm{km\,s^{-1}}$, which we adopt as an estimate of the
line-of-sight motion associated with G301A. This interpretation is
model-dependent because radio-recombination-line centroids can also be
affected by optical-depth variations, maser amplification and unresolved
kinematic structure.

Combining the inferred tangential and line-of-sight velocities gives
$\simeq 37~\mathrm{km\,s^{-1}}.$
The corresponding inclination of the motion relative to the plane of the sky
is
$\simeq 59^\circ.$
Thus, under the bow-shock interpretation, G301A has a substantial
line-of-sight velocity component and a three-dimensional speed exceeding the
conventional $30~\mathrm{km\,s^{-1}}$ threshold used to identify runaway
stars. The inferred space velocity therefore supports its classification as a
runaway massive star. The bright H29$\alpha$ component is blueshifted by
approximately $40~\mathrm{km\,s^{-1}}$ relative to the systemic molecular-gas
velocity of $-39.6~\mathrm{km\,s^{-1}}$, further demonstrating that the
ionized gas associated with G301A is not stationary with respect to the natal
cloud.

For G301B, the projected separation implies a tangential velocity of
$\sim91~\mathrm{km\,s^{-1}}$ under the common-origin assumption. Its
H29$\alpha$ line is centered at $-40.17\pm0.15~\mathrm{km\,s^{-1}}$, close to
the systemic velocity of the molecular cloud.
Hence, the motion of G301B is predominantly in the
plane of the sky, its tangential velocity alone being sufficient to classify it as a
runaway-star candidate.

Taken together, the projected separations, inferred velocities and alignment
of G301A and G301B with the explosion center support the interpretation that
they are runaway massive stars associated with the same recent dynamical
event. G301A is inferred to move through a dense part of the natal cloud,
producing observable ionized- and molecular-gas disturbances, whereas G301B
appears to travel through a less dense environment and consequently produces
a weaker interaction signature. Future multi-epoch astrometric measurements
of the compact continuum sources will provide a direct test of their
plane-of-sky velocities and their proposed common origin.

\section{Discussion}
The principal result of this work is the conjunction of three independent observational blueprints near G301A: blueshifted ionized gas, arc-like molecular emission around the proposed trajectory, and spatial correlation between velocity-dispersion and temperature enhancements. In the runaway-star scenario, these patterns arise naturally as the star and its ionized wind interact with an inhomogeneous natal core. The density map further offers a qualitative explanation for why the eastern and western sides respond differently and why an analogous molecular wake is not detected toward G301B.

\begin{figure}[tbp]
\centering
\includegraphics[width=\linewidth]{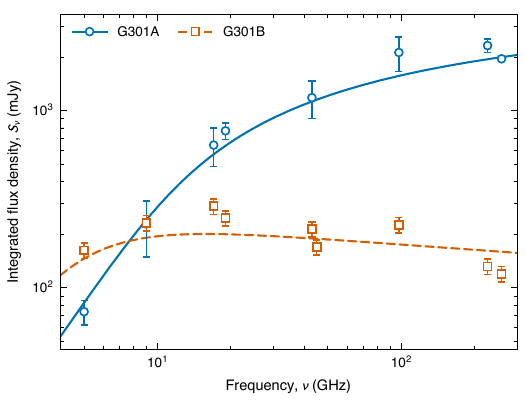}
\caption{Radio-to-millimetre spectral energy distributions of G301A and G301B.
Open blue circles and open orange squares show the measured integrated flux densities of G301A and G301B, respectively; the vertical error bars represent the quoted measurement uncertainties. The solid blue curve shows the free--free model for G301A with $n_e(r)\propto r^{-3/2}$, whereas the dashed orange curve shows the uniform-density free--free model for G301B. The electron temperature was fixed at $T_e=10^4$~K. Both axes are logarithmic.}
\label{fig:SED}
\end{figure}

Fig.~\ref{fig:SED} shows the radio-to-millimetre spectral energy
distributions (SEDs) of the compact \ion{H}{2} regions G301A and G301B over the
frequency range 5--258~GHz.

We modelled the SEDs to constrain the physical properties of the ionized
regions. Motivated by the core--halo morphology of G301A, we adopted a radially
varying electron-density distribution, $n_e\propto r^{-3/2}$, and fixed the
electron temperature to $T_e=10^4$~K \citep{Keto2003}. For G301B, whose
morphology and recombination-line spectrum are simpler, we adopted a
uniform-density model. The posterior distributions of the model parameters
were sampled using the \texttt{emcee} implementation of the affine-invariant
Markov chain Monte Carlo method. For G301A, the density-gradient model gives an
electron density of $n_{e,\mathrm{out}}=2.51^{+0.26}_{-0.22}\times10^{5}~\mathrm{cm}^{-3}$  at the outer boundary of the
ionized region, corresponding to a radius of $R_{\mathrm{out}}=782^{+44}_{-45}$~au at the adopted distance of 2.03~kpc. This value should be
interpreted as an effective boundary density because departures from spherical
symmetry and the unresolved structure of the innermost region are not included
in the model.

Assuming that G301A is optically thin at 258~GHz, its measured flux density
of 2.65~Jy implies a Lyman-continuum photon rate of
$\simeq1.5\times10^{48}$~s$^{-1}$, following the formulation of
\citet{Schraml1969}. This ionizing photon rate is consistent with a B0
zero-age main-sequence star \citep{Vacca1996ApJ}. The SED of G301B is well
reproduced by a uniform-density model with an electron density of $n_e\sim1\times10^5$cm$^{-3}$
and turnover frequency of  $\nu_t=6.0 $~GHz, equivalent to an emission measure of
$\mathrm{EM}\sim1.3\times10^8$~pc~cm$^{-6}$.
Using the 98 GHz flux density of 0.174~Jy we
derive a Lyman-continuum photon rate of
$\simeq8.7\times10^{46}$~s$^{-1}$ which can be supplied
by a B1.5 zero-age main-sequence star.
The SED modelling therefore indicates that G301A hosts the
more powerful ionizing source and a more strongly stratified ionized region,
whereas G301B is consistent with a weaker source embedded in a simpler ionized
structure. Together with the contrasting molecular environments, these
differences help explain why a pronounced interaction signature is detected
toward G301A but not toward G301B.

In the CH$_3$CN fits cube, we identify pixels where the majority of CH$_3$CN transitions toward G301A appear in absorption. In these regions, the absorption analysis allows us to estimate the ionized gas emission measure. Following this approach (see \rev{Appendix}~\ref{parameters} for details), we derive a maximum emission measure of ${\rm EM}=3.2\times10^{10}$~pc~cm$^{-6}$. This value is indicative of the extreme physical conditions typical of ultracompact \ion{H}{2} regions surrounding young massive stars and corresponds to a free--free turnover frequency of approximately $\sim80$~GHz assuming electron temperature, $T_e$, of 10$^4$~K. 

The contrasting RRL kinematics of G301A and G301B \rev{(Figure~\ref{fig:Spectra}(b,d) and Appendix~\ref{sec:rrl})} further support the proposed
runaway-star scenario. Toward G301A, the systematic shift of the RRL peak from
$-57.7$ to $-73.1~\mathrm{km\,s^{-1}}$ with decreasing principal quantum
number indicates that the different transitions probe ionized gas with
different velocities. All detected RRLs are substantially blueshifted from the
systemic molecular-cloud velocity of $-39.6~\mathrm{km\,s^{-1}}$, with the
largest offset observed for H29$\alpha$ (the line with the smallest principal quantum number in our data). This behaviour is consistent with a
kinematically structured bow shock in which the RRL transitions sample
different regions of the ionized shell, although non-LTE excitation,
optical-depth effects and possible maser amplification prevent a unique
interpretation of the velocity trend. In contrast, the RRLs toward G301B are
well described by single Gaussian profiles with an average centroid of
$-38.8\pm0.5~\mathrm{km\,s^{-1}}$, consistent with the ambient cloud, and an
average linewidth of $28.9\pm1.3~\mathrm{km\,s^{-1}}$. Thus, the ionized gas
around G301B shows no substantial line-of-sight velocity relative to the
cloud; this does not exclude its runaway nature because its stellar wind is likely to be not strong enough and its inferred motion
may occur predominantly in the plane of the sky. The markedly different RRL
properties therefore agree with a picture in which G301A moves through and
strongly perturbs dense molecular material, whereas G301B travels through a
less dense environment and produces a simpler, more nearly classical compact
\ion{H}{2} region.

\begin{acknowledgments}
This work is supported by the Science Committee of the Ministry of Science and Higher Education of the Republic of Kazakhstan (Grant No. AP26102915), National Key R\&D Program of China under grant Nos. 2022YFA1603103, and Chinese National Foreign Expert Individual Project (Project No. 110000352520258002).
EA is supported by Nazarbayev University Faculty Development Competitive Research Grant Program (no. 040225FD4713). SYP and DAL were supported by the Russian Ministry of Science and Higher Education, No. FEUZ-2026-0012. 
Support was also provided by the Spanish program Unidad de Excelencia 
María de Maeztu financed by MCIN/AEI/10.13039/501100011033, and by the 
MaX-CSIC Excellence Award MaX4-SOMMA-ICE. 
DMAM acknowledges RES resources provided by BSC in MareNostrum to AECT-2025-3-0020. 
This paper makes use of the following ALMA data: ADS/\allowbreak{}JAO.ALMA\#\allowbreak{}2015.1.01371.S
ADS/\allowbreak{}JAO.ALMA\#\allowbreak{}2019.1.00685.S
ADS/\allowbreak{}JAO.ALMA\#\allowbreak{}2021.1.00095.S.
ALMA is a partnership of ESO (representing its member states), NSF (USA) and NINS (Japan), together with NRC (Canada), MOST and ASIAA (Taiwan), and KASI (Republic of Korea), in cooperation with the Republic of Chile. The Joint ALMA Observatory is operated by ESO, AUI/NRAO and NAOJ. The Australia Telescope Compact Array is part of the Australia Telescope National Facility (https://ror.org/05qajvd42) which is funded by the Australian Government for operation as a National Facility managed by CSIRO. We acknowledge the Gomeroi people as the Traditional Owners of the Observatory site.
\end{acknowledgments}

\begin{contribution}
T.K. led the project and carried out the overall analysis of the radio
continuum, ionized-gas kinematics, and molecular-gas morphology and
kinematics. A.M.S. made the original discoveries and developed the central
scientific ideas and interpretation of the study. S.Y.P. performed the
CH$_3$CN radiative-transfer modelling and derived the molecular-gas
temperature and density distributions and the ionized-gas parameters.
D.M.-A.M. developed the theoretical context for the runaway-star and
bow-shock interpretation and prepared the schematic representation of the
proposed scenario. G.G. and A.E.G. led the 258-GHz observations and processed
the corresponding data. T.K. and G.G. performed the SED analysis. M.V. explored ATCA data. All authors
contributed to the interpretation of the results and to the preparation and
revision of the manuscript.
\end{contribution}

\paragraph*{Data availability.}\enspace The calibrated data used in this work are available from the ALMA archive under project codes 2015.1.01371.S, 2019.1.00685.S and 2021.1.00095.S and from ATCA project C3138. Analysis scripts are available at the repositories cited in the \rev{Appendix}.
\paragraph*{Competing interests.}\enspace The authors declare no competing interests.

\clearpage
\appendix
\restartappendixnumbering
\section{Detailed Methods and Supporting Figures}\label{sec:methods}
\subsection{Observations}\label{sec:obs}
We observed the star-forming region IRAS~12326--6245 with the Atacama Large Millimeter/submillimeter Array (ALMA) in Band~6, covering the frequency range from 256.3 to 259.6~GHz. The ALMA 12-m array was used, providing a primary-beam field of view of $\sim22\arcsec$ (FWHM) at these frequencies, sufficient to encompass both compact \ion{H}{2} regions and their immediate molecular environment.

The correlator was configured with four spectral windows in dual-polarization mode. The first spectral window was centered at 256.302035~GHz, with a bandwidth of 1875~MHz and a channel spacing of 1.129~MHz, optimized to map the H29$\alpha$ recombination line emission tracing ionized gas. The second and third windows were centered at 258.388716~GHz and 259.599448~GHz, respectively, each with 234.38~MHz bandwidth and 488.281~kHz channels (corresponding to $\sim0.56$~\kms\ at these frequencies). These high spectral-resolution setups were selected to capture high-excitation transitions of SO$_2$, which trace hot, dense gas and are good probes of the kinematics near massive young stars. The fourth window was centered at 257.325000~GHz with 468.75~MHz bandwidth and 488.281~kHz resolution, covering the CH$_3$CN $J$=14--13 $K$-ladder, a well-established temperature and density probe across both extended warm gas and compact hot-core structures. To trace inner rotating/infalling regions, transitions with high upper-level energies are particularly valuable; the selected SO$_2$ lines have $E_{\rm u}\sim$471--531~K, while the CH$_3$CN $J$=14--13 ladder spans $E_{\rm u}\sim$92--670~K, enabling sensitivity to both moderate and extreme excitation conditions.

Calibration and reduction were carried out using the Common Astronomy Software Applications package \texttt{CASA} \citep{McMullin}, following the standard ALMA pipeline procedures. A bright quasar was used to calibrate the instrumental bandpass (J1427--4206), another quasar was used for complex gain (phase/amplitude) calibration (J1254--6111), and a flux calibrator (J1107--4449) set the absolute flux density scale. The on-source integration time was 35~min. The achieved synthesized beams and rms sensitivities for each spectral window are summarized in Table~\ref{tab:1}. After applying bandpass, complex gain, and flux calibration, we inspected the calibrated visibilities and flagged residual bad data when necessary.

Continuum subtraction was performed in the $uv$-domain using the \texttt{CASA} task \texttt{uvcontsub}. Line-free channels were identified in each spectral window and fitted with a low-order polynomial to estimate the continuum level directly from the visibilities. The resulting continuum-subtracted measurement sets were used to generate spectral-line image cubes, while the same line-free channels were also used to form the continuum dataset.

Imaging was performed with \texttt{tclean}. For the continuum, we combined the line-free channels across the spectral windows to maximize sensitivity and produced deconvolved maps using standard CLEAN masks. For spectral-line cubes (H29$\alpha$, CH$_3$CN, SO$_2$), we imaged at the native channel spacing (488.281~kHz or 1.129~MHz, depending on the window), and applied primary-beam correction when measuring fluxes and constructing maps over the full field. Moment maps (integrated intensity, intensity-weighted velocity, and velocity dispersion) were derived from the cleaned cubes after applying conservative intensity thresholds to minimize noise bias, and were used in the analysis of ionized-gas kinematics (H29$\alpha$) and dense-gas excitation/kinematics (CH$_3$CN and SO$_2$).

We used ATCA observations of IRAS~12326--6245 obtained under project C3138
between December 2016 and February 2017. We used a $\sim$ 2 GHz bandwidth data centered at 5 GHz (C band), 9 GHz (X band) , 17 and 19 GHz (K band), and 43 and 45 GHz (Q-band). Array configuration spanned between 6 km for bands C and X, 1.5 km for band K, and 750 m for Q band. Phase center of the telescope was directed toward $12^{\mathrm h}35^{\mathrm m}35.13^{\mathrm s}$\,$-63^{\circ}02^{\prime}31.70^{\prime\prime}$(ICRS). 
Data were reduced, calibrated following standard procedures using the Miriad software \citep{Sault1995}. Flux calibration scaling was fixed by comparing with calibrator PKS 1934-638. Atmospheric antenna based complex gain variations were calibrated by regularly observing the gain calibrator PKS 1305-668 every 10 min. Deconvolution and imaging was performed using the clean task inside Miriad. 

We complemented the above data with 3 mm continuum and line data from the ATOMS survey \citep{2020MNRAS.496.2790L,2021MNRAS.505.2801L} and 1.3 mm continuum and line data from the QUARKS survey \citep{2024RAA....24b5009L}. In both surveys, ACA and ALMA 12-m array data were combined for imaging.  Details on the data reduction of the two surveys can be found in \citep{2021MNRAS.505.2801L,2024RAA....24b5009L}. For the 3 mm continuum emission of G301A and G301B, the achieved beam size is 3.01\arcsec $\times$2.38\arcsec\,and the corresponding continuum rms level is 10.8 mJy\,beam$^{-1}$. The beam size and the rms level of the 1.3 mm continuum emission is 0.27\arcsec $\times$0.22\arcsec\,and 0.63 mJy\,beam$^{-1}$, respectively.

\begin{table}[!t]
\centering
\caption{Observational parameters.\label{tab:1}}
\setlength{\tabcolsep}{4pt} 

\begin{adjustbox}{width=\textwidth}
\begin{tabular}{l c c c c c c}
\toprule
Transition & Center Freq. & Bandwidth & Vel. res. & Synthesized beam & P.A. & rms noise\\
 & (GHz) & (GHz) & (\kms) & (\arcsec) & ($^\circ$) & (mJy\,beam$^{-1}$)\\
\midrule
H29$\alpha$ & 256.302035 & 1.87500 & 1.320 & 0.23$\times$0.19 & $-25.2$ & 5.2 \\
\so\ $v{=}0\ 30(4,26){-}30(3,27)$ & 259.599448 & 0.23438 & 0.564 & 0.22$\times$0.19 & $-24.3$ & 3.2 \\
\so\ $v{=}0\ 32(4,28){-}32(3,29)$ & 258.388716 & 0.23438 & 0.566 & 0.22$\times$0.19 & $-21.4$ & 2.5 \\
\ch\ $v{=}0\ J{=}14{-}13$ ladder & 257.325000 & 0.46875 & 0.569 & 0.26$\times$0.20 & $-8.3$ & 4.4 \\
\bottomrule
\end{tabular}
\end{adjustbox}
\end{table}

\subsection{Kinematics of the ionized gas}\label{sec:rrl}

The determination of the kinematics of  the ionized gas from radio recombination lines (RRLs) is not straightforward due to the complexity of excitation processes, including the possibility of maser amplification that may vary across the source, and from other effects associated with radiative transfer in ionized regions in which the gas distribution is not well constrained. 

\rev{Figure~\ref{fig:Spectra}(b,d) shows the H29$\alpha$, H30$\alpha$, H40$\alpha$ and H50$\beta$ spectra toward the peak positions of G301A and G301B, respectively.} To facilitate comparison of the line shapes between different transitions, the H30$\alpha$, H40$\alpha$, and H50$\beta$ spectra are scaled relative to H29$\alpha$.

The RRL emission from G301B  \rev{(Figure~\ref{fig:Spectra}(d))} is well fitted with single Gaussian profiles for all lines. The line center velocities are, within the errors, the same for all transitions with an average value of $-38.8\pm0.5$ km s$^{-1}$, close to the velocity of the ambient medium of $-39.6$ km s$^{-1}$ \citep{Zhang2023}, and the average linewidth is 28.9 $\pm$1.3 km s$^{-1}$. This suggests that the ionized gas surrounding G301B is comparatively simple
and has no substantial line-of-sight velocity relative to the molecular
cloud. This does not exclude rapid stellar motion predominantly in the plane
of the sky.

On the other hand, the peak velocity of the emission in the different RRLs from G301A shows a systematic shift toward bluer velocities with decreasing principal quantum number $n$. Table \ref{tab:g301a_rrl_peak_velocities} gives the peak velocity of all the observed RRLs.
The velocities range from  -73.1 to -57.7 km s$^{-1}$. \rev{This result suggests that} the emission from ionized gas in G301A is produced in a bow shock structure rather than in a simple classical \ion{H}{2} region. The observed trend could be explained if different lines trace different regions of the ionized bow shock shell with a velocity gradient. A detailed physical model to explain the observed shifts is beyond the scope of this paper. 

\begin{table}[ht]
\centering
\caption{Peak velocities of the observed radio recombination lines toward G301A.}
\label{tab:g301a_rrl_peak_velocities}
\begin{tabular}{lccc}
\hline
RRL &
Rest frequency &
Peak velocity &
Channel spacing \\
&
(MHz) &
(km\,s$^{-1}$) &
(km\,s$^{-1}$) \\
\hline
H29$\alpha$ & 256302.035 & $-73.13 \pm 0.57$ & 1.142 \\
H30$\alpha$ & 231900.928 & $-68.57 \pm 0.32$ & 0.631 \\
H40$\alpha$ &  99022.952 & $-64.02 \pm 0.74$ & 1.478 \\
H50$\beta$  &  99225.208 & $-57.67 \pm 0.74$ & 1.475 \\
\hline
\end{tabular}
\end{table}

Instead, for the purpose of this study, we focus on the observational result that the emission peaks of all detected RRLs toward G301A are significantly blueshifted with respect to the systemic velocity of the surrounding molecular gas, and that the largest shift in our data set is observed in the H29$\alpha$ line. This result provides direct evidence that the star is not at rest within the parental molecular cloud but moving toward the observer.

\subsection{Compactness of the \texorpdfstring{H29$\alpha$}{H29alpha} emission region}

The intrinsic size of the H29$\alpha$ emitting region was estimated by deconvolving the observed image size from the ALMA synthesized beam using
\[
\theta_{\rm src} = \sqrt{\theta_{\rm obs}^{2}-\theta_{\rm beam}^{2}}.
\]
Using an observed size of $0.243'' \times 0.207''$ and a beam size of $0.228'' \times 0.187''$, we derive a deconvolved source size of $0.085'' \times 0.089''$, corresponding to $\sim$173~au $\times$ 181~au at a distance of 2.03~kpc. The compact dimensions indicate that the ionized gas remains tightly confined to the immediate vicinity of the central massive source.

\subsection{Molecular and ionized gas parameters}\label{parameters}

\begin{figure}[p]
\centering
    \includegraphics[width=\textwidth]{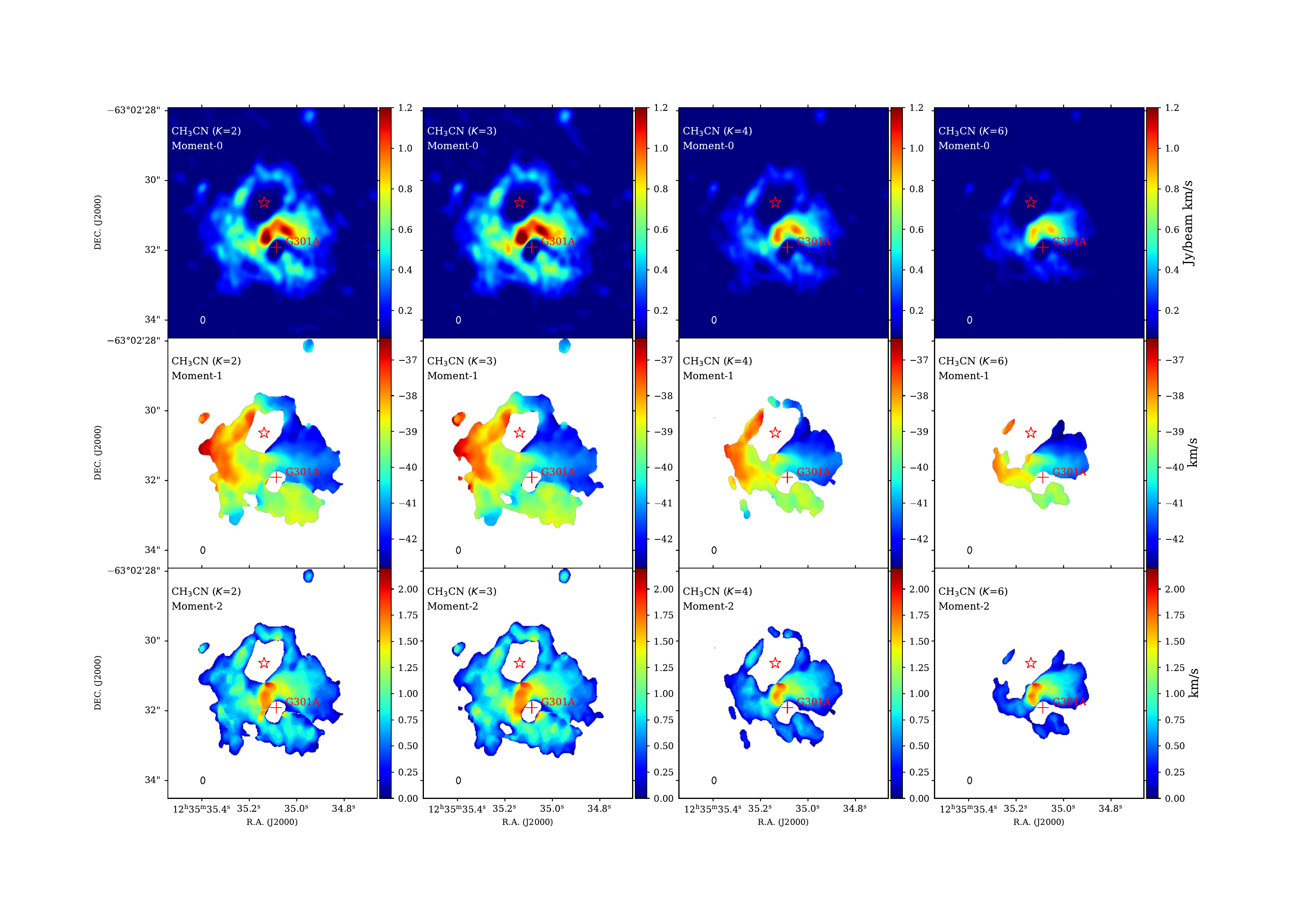}
\caption{\rev{Images of the velocity integrated intensity (moment-0; upper panels), intensity weighted velocities 
(moment-1; middle panels) and velocity–dispersion (moment-2; lower panels) in the CH$_3$CN ($J=14\rightarrow13$) $K$=2, 3, 4 and 6 transitions.}}
\label{fig:ch3cn_full}
\end{figure}

\rev{Figure~\ref{fig:ch3cn_full} shows the complete set of CH$_3$CN moment maps.}

The CH$_3$CN lines were employed to derive maps of molecular and ionized gas parameters in G301.1364–00.2249A\footnote{The Julia script used to fit the CH$_3$CN lines and map excitation conditions is available at \url{https://github.com/ParfenovS/Data_reduction/blob/main/G301.1364m00.2249A/fit_CH3CN_lines_G301.jl}}. Radiative transfer model files required for the fitting procedure are available upon authors' request. In order to create these maps, we fitted the observed CH$_3$CN line profiles from Table~\ref{table:CH3CNlines} with Gaussian components and compared the amplitudes of the strongest Gaussian components with theoretical brightness temperatures.

\begin{table}[htbp]
\caption{List of CH$_3$CN lines used to estimate molecular and ionized gas parameters.}
\begin{tabular}{lccc}
\hline
Transition & Frequency, GHz & Einstein coefficient, s$^{-1}$ & Upper level energy, K \\ \hline
$14_0 \rightarrow 13_0$ & 257.5273839 & 0.001476 & 92.7 \\
$14_1 \rightarrow 13_1$ & 257.5224279 & 0.001469 & 99.8 \\
$14_2 \rightarrow 13_2$ & 257.5075619 & 0.001446 & 121.3 \\
$14_3 \rightarrow 13_3$ & 257.4827919 & 0.001408 & 157 \\
$14_4 \rightarrow 13_4$ & 257.4481282 & 0.001354 & 207 \\
$14_6 \rightarrow 13_6$ & 257.3491798 & 0.001203 & 349.7 \\
$14_7 \rightarrow 13_7$ & 257.2849354 & 0.001104 & 442.4 \\
$14_8 \rightarrow 13_8$ & 257.2108775 & 0.00099 & 549.4 \\
\hline
\end{tabular}
\label{table:CH3CNlines}
\end{table}

Gaussian profile parameters were estimated using an algorithm that resembles the CLEAN method \citep{1974A&AS...15..417H} used in interferometric imaging. Hereafter, a spectral feature corresponding to a CH$_3$CN line that consists of one or more overlapping Gaussian components is referred to as a blend. In pixels where most CH$_3$CN lines appear in absorption, the intensities within the blend were multiplied by $-1$ before fitting; after the fit, the amplitudes of the resulting Gaussians were multiplied by $-1$. A general description of the Gaussian-fitting algorithm is provided below; technical details are available in the source code.

\begin{enumerate}
\item Initialize an empty set of spectral points, $S$. For a given spectral blend, identify the point of maximum intensity. If this maximum intensity is below $5\sigma$, proceed to step 4; otherwise, add this point and its two immediate neighbors (at lower and higher frequencies, respectively) to $S$. The noise level, $\sigma$, is calculated for each pixel as the standard deviation of the intensity in channels used for continuum fitting during ALMA data reduction.
\item Identify a spectral point $p_i \notin S$ adjacent to the lowest-frequency point in $S$. If the intensity at $p_i$ is non-positive, or if the supplementary criterion described below is not met, cease adding points with frequencies lower than the peak. Otherwise, add $p_i$ to $S$. Repeat this procedure for the point adjacent to the highest-frequency member of $S$. Return to step 2. The supplementary criterion is as follows: if the number of points in $S \cup p_i$ exceeds 3, a Gaussian is fitted to the points in $S \cup p_i$; $p_i$ is only accepted into $S$ if the maximum absolute difference and the root-mean-square difference between the fit and points in $S \cup p_i$ do not exceed $\sigma$.
\item If there are more than 3 points in $S$, fit Gaussian to points from $S$, add this Gaussian to $G$, subtract this Gaussian from blend, go to step 1. If $S$ contains fewer than 4 points, remove the peak point from the blend and return to step 1.
\item Identify pairs of Gaussians in $G$ shifted in frequency by less than 10 per cent of their Doppler $b$ parameter. Remove the lower-amplitude component from each such pair.
\item Define the range for the $b$ parameter for Gaussians in $G$ as the mean $b \pm$ the standard deviation of $b$ across all components in $G$. This range will be used to limit the fit at the next step.
\item Perform the global fit of the observed blend using all Gaussians from $G$ simultaneously. The initial solution for this fit is the set of Gaussian parameters from $G$. The amplitudes of Gaussians during the fit have been constrained to their initial values $\pm \sigma$. The Gaussian center positions have been constrained to their initial values $\pm3b$.
\item Identify pairs of Gaussians in $G$ shifted by less than 50 per cent of their Doppler $b$ parameter and remove the weaker components from each such pairs. Remove from $G$ any Gaussians with amplitudes below $3\sigma$. If any components were removed from $G$, return to step 6.
\item Start with an empty set of Gaussians $G_f$ that will be the final Gaussians set used to estimate the physical conditions.
\item Move the strongest Gaussian from $G$ into $G_f$.
\item Perform the global fit of the observed blend using all Gaussians from $G_f$ simultaneously. If the number of Gaussians per CH$_3$CN line in $G_f$ is lower than 2, and the difference between the model and observed blend is larger than $5\sigma$, and $G$ is not empty, return to step 9.
\item Estimate uncertainties for the Gaussian parameters from $G_f$ using the Markov chain Monte-Carlo (MCMC) method, analogously to e.g. \citet{2024A&A...685A.164J}.
\end{enumerate}

The fit of Gaussian or Gaussians to some set of spectral points has been performed with the Particle Swarm algorithm \citep{2009ITSMB..39.1362Z} from the Julia Optim package, followed by a least-squares fit via the Levenberg-Marquardt algorithm in the LsqFit.jl package\footnote{\url{https://github.com/JuliaNLSolvers/LsqFit.jl}}. The full width at half maximum (FWHM) of the components was constrained to a range of 1.5 to 6 km~s$^{-1}$ determined through preliminary fits across various regions of the data cube using the Cube Analysis and Rendering Tool for Astronomy \citep[CARTA][]{2021zndo...4905459C}. The MCMC ensemble sampler employed was the affine-invariant sampler \citep{2010CAMCS...5...65G} provided by the Julia package AffineInvariantMCMC \footnote{\url{https://github.com/madsjulia/AffineInvariantMCMC.jl}}. The number of walkers and samples per walker were set to $(6 \times (\rm{number\, of\, Gaussian\, components}) + 2)$ and 100000, respectively. These values were chosen to keep computational time feasible and may not provide the sampling convergence according to criteria recommended by \citet{2021BayAn..16..667V}. We have verified that their further increases did not significantly alter \rev{the uncertainties derived} from the 16th and 84th percentiles of MCMC samples.

\begin{figure}[tbp]
\centering
    \includegraphics[width=0.60\linewidth]{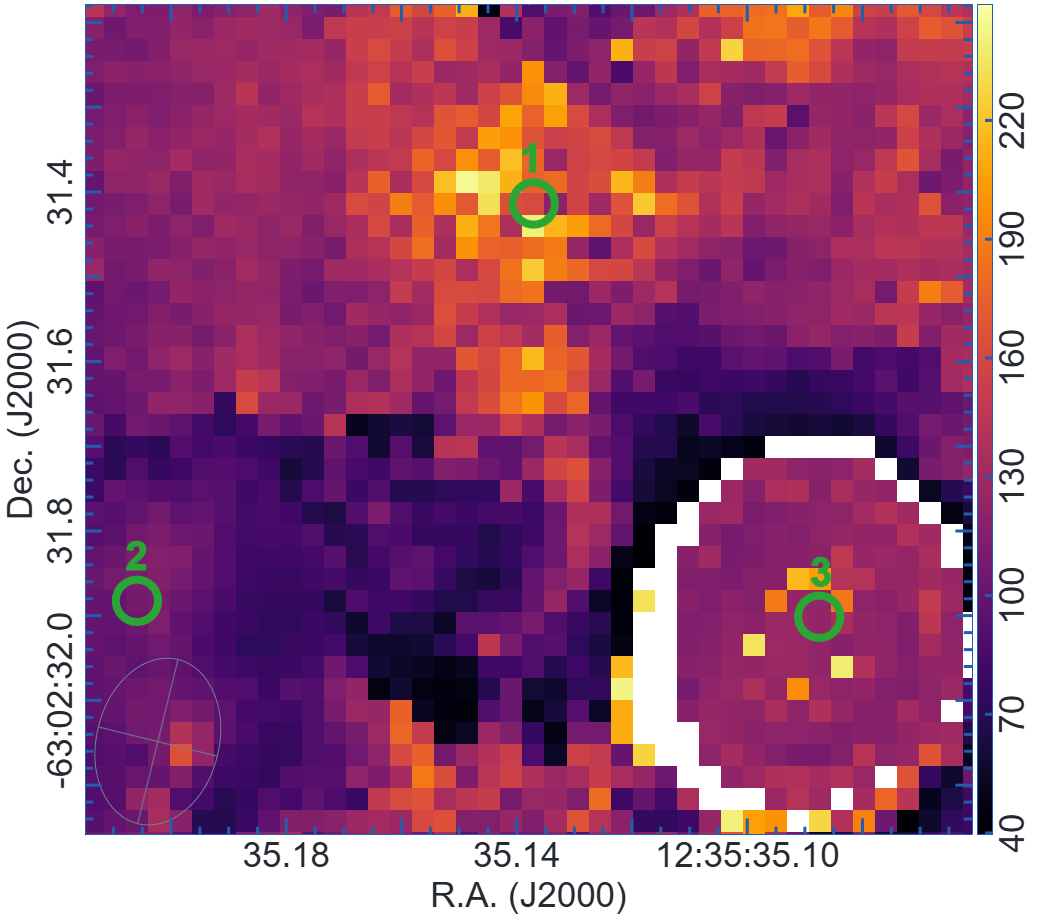}
\caption{The gas temperature map in color overlaid by the positions of pixels for which we present the results of CH$_3$CN lines fitting (green circles). The temperatures are denoted with color and given in K. The ALMA beam is shown with grey ellipse in the lower left corner.}
\label{fig:Tgas_pixels}
\end{figure}

\begin{figure}[tbp]
\centering
    \includegraphics[width=\linewidth,height=0.76\textheight,keepaspectratio]{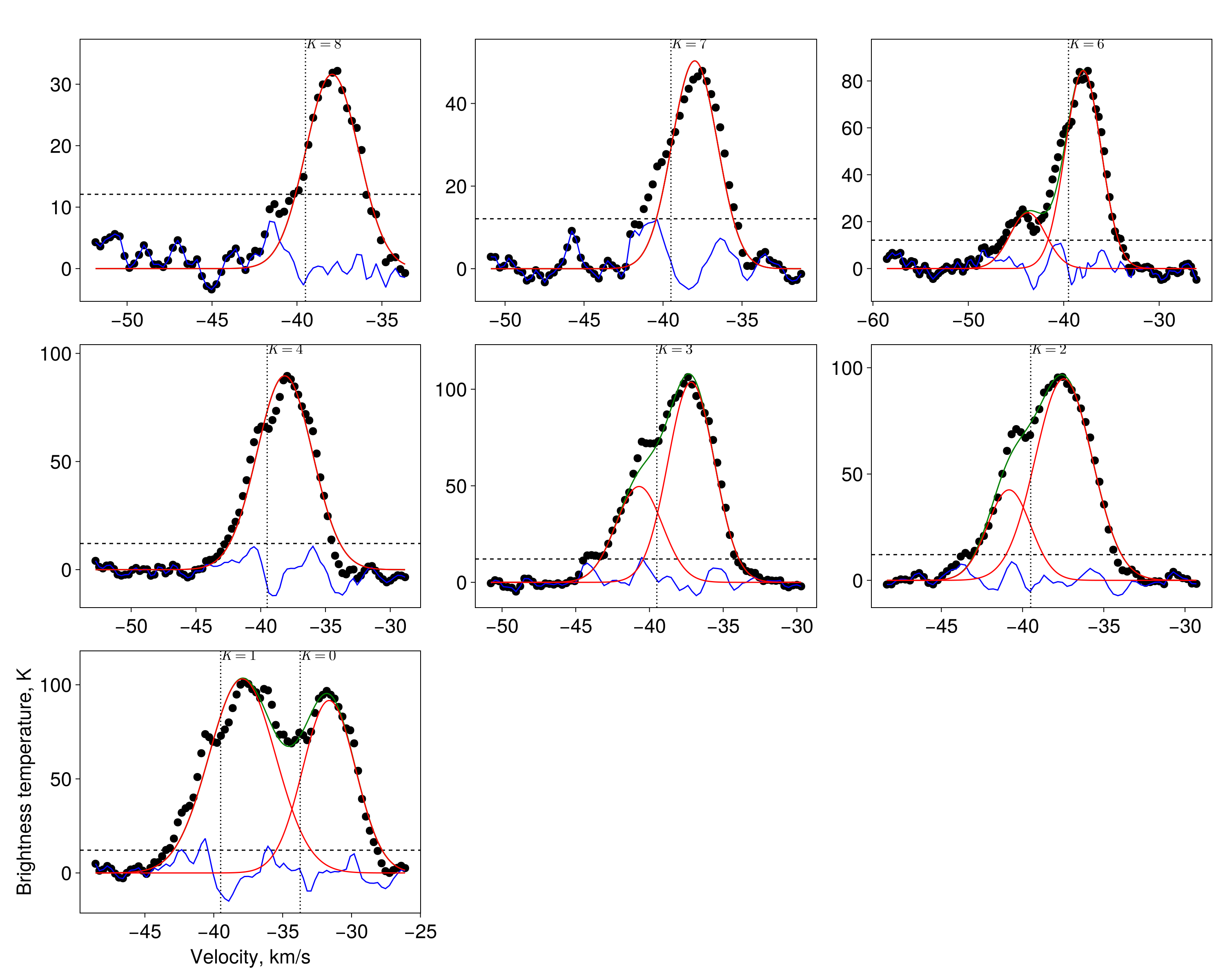}
\caption{The observed CH$_3$CN lines towards pixel 1 denoted with black dots and the results of Gaussian fitting. The red line denotes the Gaussian components, while the green line denotes the sum of Gaussian components. The difference between the observed spectra and the sum of Gaussian components is denoted with blue line. The vertical dotted line denotes IRAS~12326--6245 systemic velocity of -39.5 km\,s$^{-1}$ \citep{Duronea2021} except $K=0$ CH$_3$CN component where the vertical dotted line is shifted at the velocity difference between $K=0$ and 1 components. The horizontal dotted line denotes $5\sigma$ level.}
\label{fig:spec_pixel1}
\end{figure}

\begin{figure}[tbp]
\centering
    \includegraphics[width=\linewidth,height=0.76\textheight,keepaspectratio]{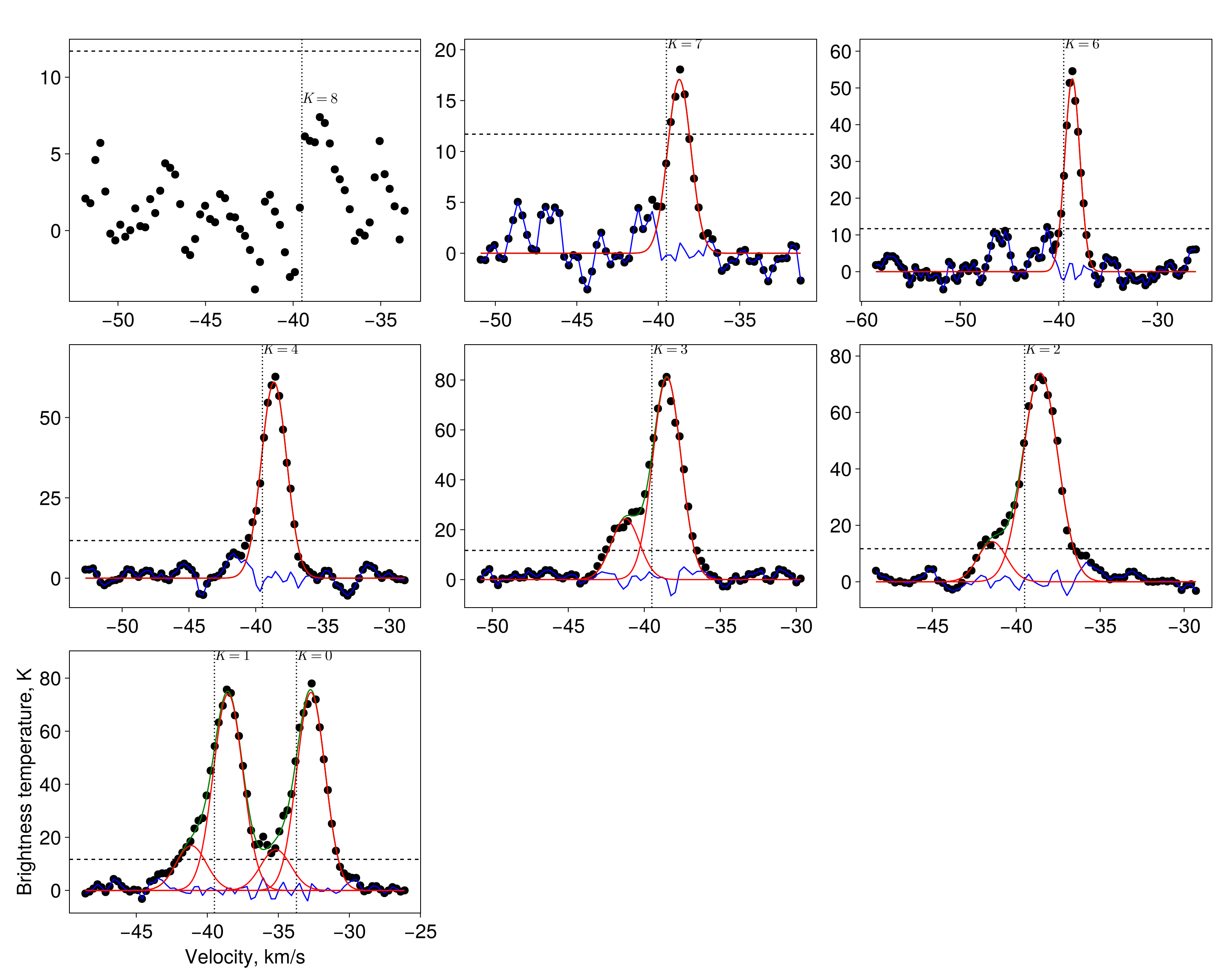}
\caption{Same as Fig.~\ref{fig:spec_pixel1} but towards pixel 2.}
\label{fig:spec_pixel2}
\end{figure}

\begin{figure}[tbp]
\centering
    \includegraphics[width=\linewidth,height=0.76\textheight,keepaspectratio]{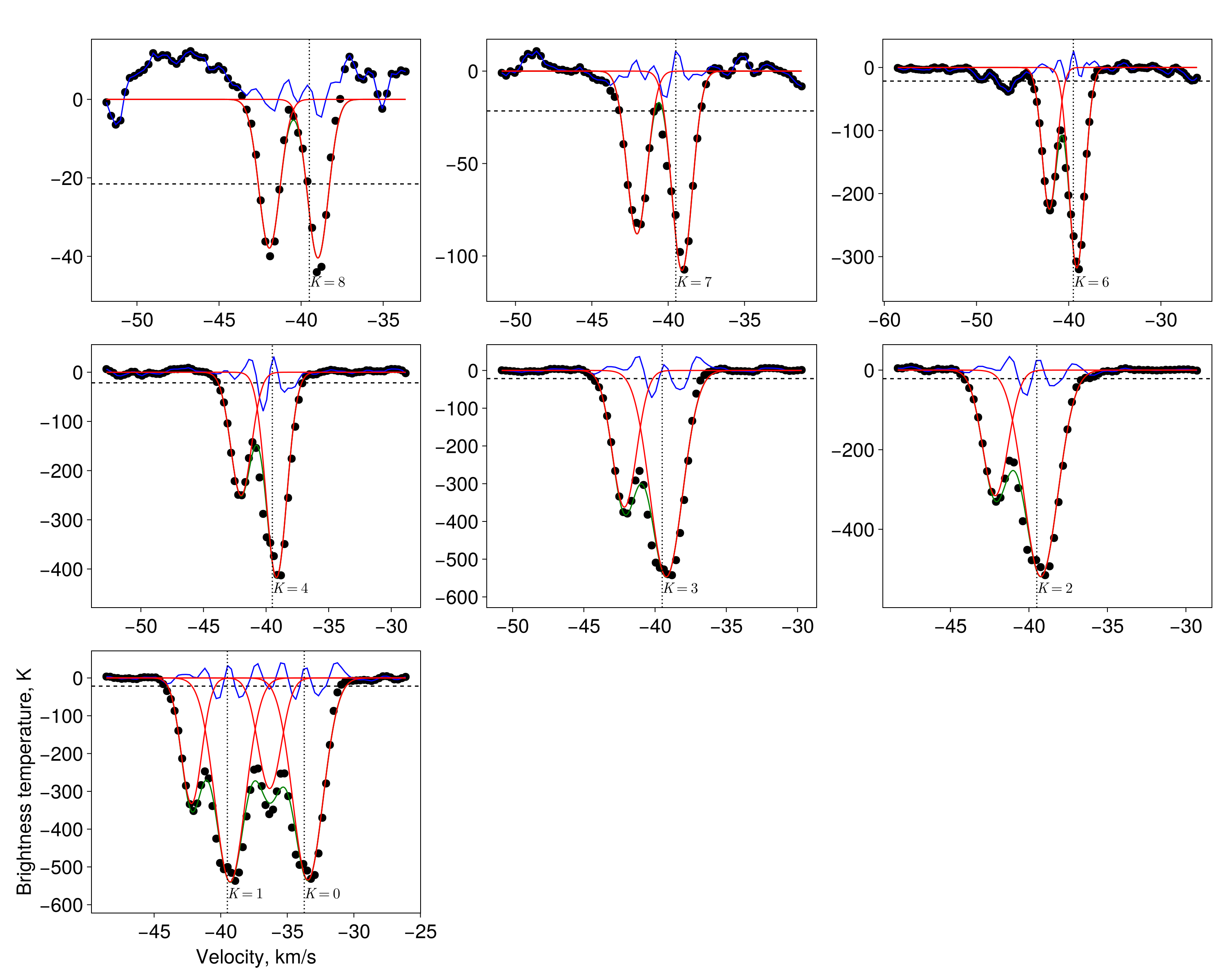}
\caption{Same as Fig.~\ref{fig:spec_pixel1} but towards pixel 3.}
\label{fig:spec_pixel3}
\end{figure}

This complicated fitting procedure is necessitated by the complex CH$_3$CN profiles, which exhibit several components in the majority of fits cube pixels. To demonstrate the observed spectra and Gaussian fitting results, we have selected three pixels shown in Fig.~\ref{fig:Tgas_pixels}. These three pixels correspond to, respectively, the line of sight toward the \ion{H}{2} region (pixel 3), toward the relatively hot gas in the region of high moment-2 values (pixel 1), and toward colder gas in the region of low moment-2 values (pixel 2). The observed spectra in these pixels and Gaussian-fitting results are shown in Fig~\ref{fig:spec_pixel1}, \ref{fig:spec_pixel2}, and \ref{fig:spec_pixel3}.

\begin{figure}[tbp]
\centering
    \includegraphics[width=0.60\linewidth]{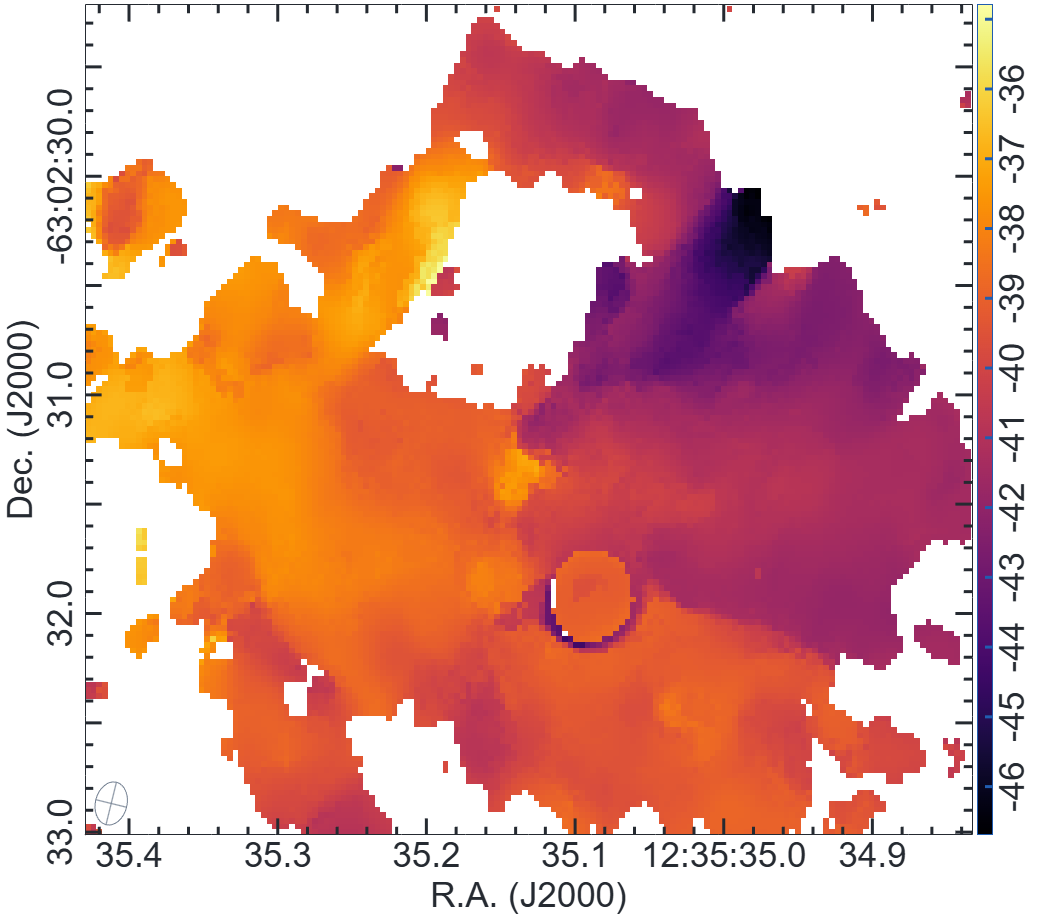}
\caption{The average LSR velocity in km\,s$^{-1}$ of the Gaussian components of CH$_3$CN lines used to estimate physical conditions of molecular and ionized gas. The ALMA beam is shown by the gray ellipse in the lower left corner.}
\label{fig:vlsr}
\end{figure}

\begin{figure}[tbp]
\centering
    \includegraphics[width=0.60\linewidth]{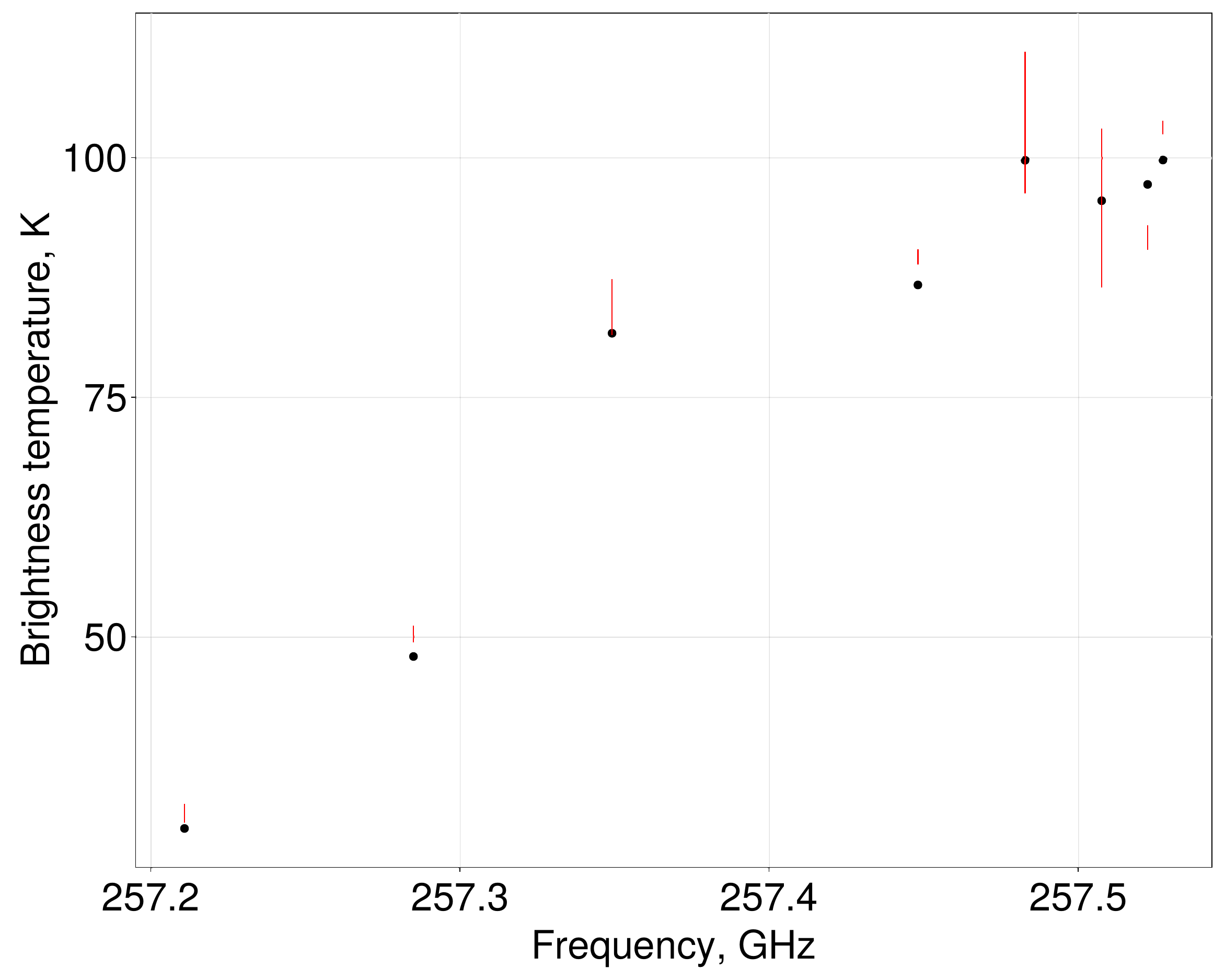}
\caption{The observed CH$_3$CN line intensities with their uncertainties (red bars) in comparison to the best fit model intensities (black dots) obtained with the LVG code towards pixel 1.}
\label{fig:fit_pixel1}
\end{figure}

\begin{figure}[tbp]
\centering
    \includegraphics[width=0.60\linewidth]{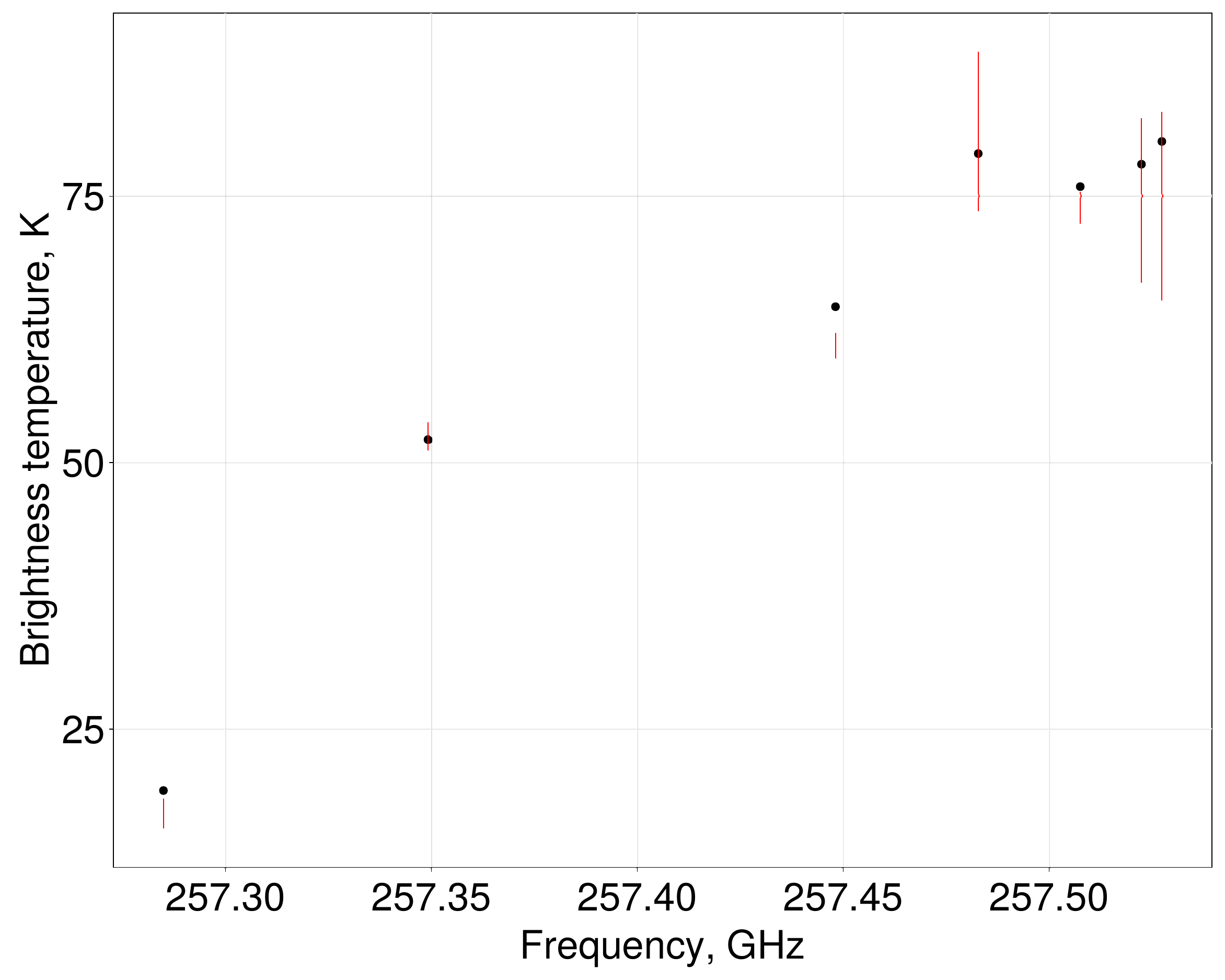}
\caption{Same as Fig.~\ref{fig:fit_pixel1} but towards pixel 2.}
\label{fig:fit_pixel2}
\end{figure}

\begin{figure}[tbp]
\centering
    \includegraphics[width=0.60\linewidth]{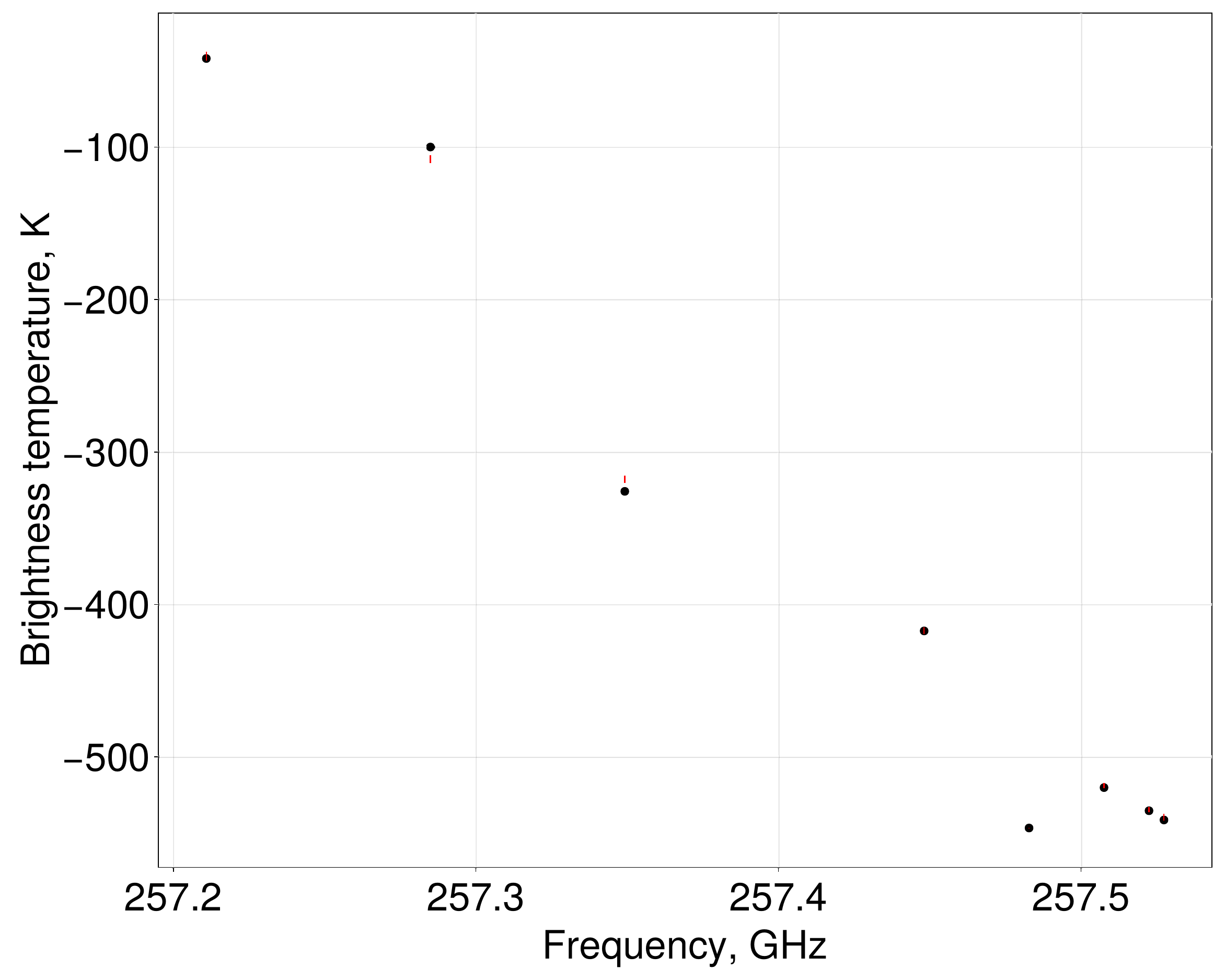}
\caption{Same as Fig.~\ref{fig:fit_pixel1} but towards pixel 3.}
\label{fig:fit_pixel3}
\end{figure}

The Gaussian components with the highest intensity have been used to estimate the specific column density of CH$_3$CN, molecular gas density $\left( n_{\rm{H2}} \right)$ and temperature $\left( T_{k} \right)$, filling factor, and ionized gas emission measure. The average velocity of these Gaussian components is shown in Fig.~\ref{fig:vlsr}. Theoretical intensities were derived from the grid of radiative transfer models calculated under the large velocity gradient (LVG) approximation using a custom code\footnote{\url{https://github.com/ParfenovS/LVG_LRT}}. The CH$_3$CN energy level sets and radiative transition rates were taken from CDMS \citep{2016JMoSp.327...95E} and processed according to \citet{2024ApJ...970..138V}, the collisional rates were taken from \citep{1986ApJ...309..331G}\footnote{The file with levels, radiative and collisional transitions can be found at \url{https://github.com/ParfenovS/Spectroscopy/tree/main/CH3CN_GreenCollisions}}. The ionized gas emission measure was estimated in the CH$_3$CN fits cube pixels where the majority of CH$_3$CN lines was in absorption. For these pixels, the radiative transfer model included, along with cosmic microwave background with a temperature of 2.7~K, the background ionized gas emission with an intensity of $\left(1 - \exp\left[-\left(\frac{\nu_t}{\nu_{ij}}\right)^2\right]\right) B(T_e)$, where $\nu_t$~---~turnover frequency; $\nu_{ij}$~---~frequency of CH$_3$CN transition; $B$~---~Planck function; $T_e$~---~electron temperature. We fixed $T_e=10^4$~K with $\nu_t$ defined as $\left[0.082 T_e^{-1.35} \rm{EM} \right]^{0.476}$\citep{2005IAUS..227..111K}, where emission measure (EM) was a free parameter of the model. Best-fit parameters were determined using AffineInvariantMCMC. To reduce computational time when sampling, we used a nearest neighbor method of interpolation of model grid intensities on parameters. The interpolation errors do not significantly impact the parameter uncertainties, as model intensity variations between adjacent grid points remain smaller than the uncertainties of the observed intensities. We utilised 10 walkers and 1,000,000 samples per walker, achieving convergence as indicated by the split-$\hat{R} < 1.01$ given by \citet{2021BayAn..16..667V}, where $\hat{R}$ is the potential scale reduction factor. As a result of MCMC sampling, we report the median of the obtained parameter distributions. The CH$_3$CN column density was obtained by multiplying the specific column density by the average FWHM of Gaussians used to determine physical conditions. Examples of the model fits to observed intensities are presented in Fig.~\ref{fig:fit_pixel1}, \ref{fig:fit_pixel2}, and \ref{fig:fit_pixel3}.

\begin{figure}[tbp]
\centering
    \includegraphics[width=0.60\linewidth]{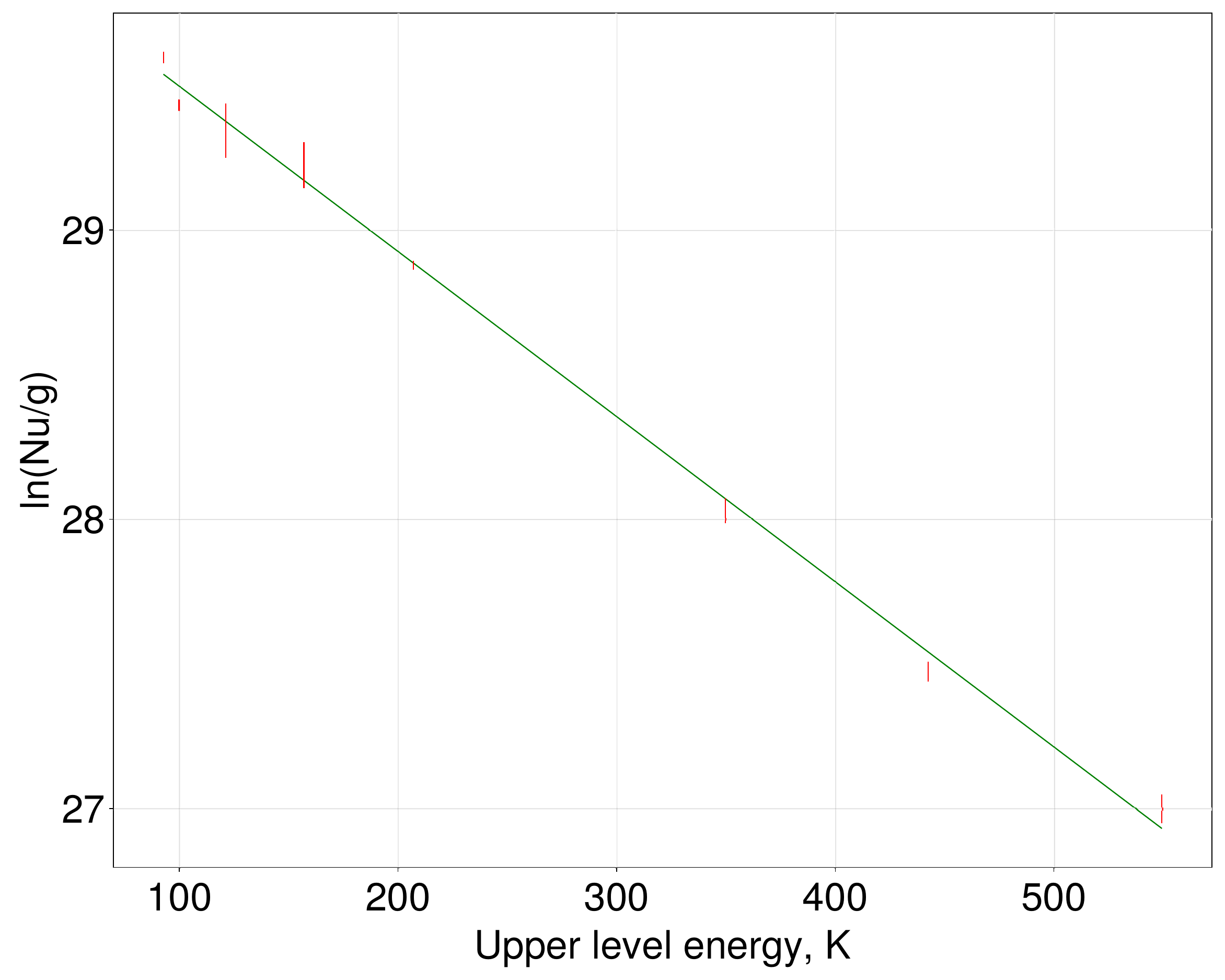}
\caption{The rotational diagram obtained for CH$_3$CN lines towards pixel 1. The red bars denote the observed column densities of upper level divided by statistical weight, and their uncertainties. The best-fit model values obtained with the rotational analysis are shown with green line.}
\label{fig:rot_pixel1}
\end{figure}

\begin{figure}[tbp]
\centering
    \includegraphics[width=0.60\linewidth]{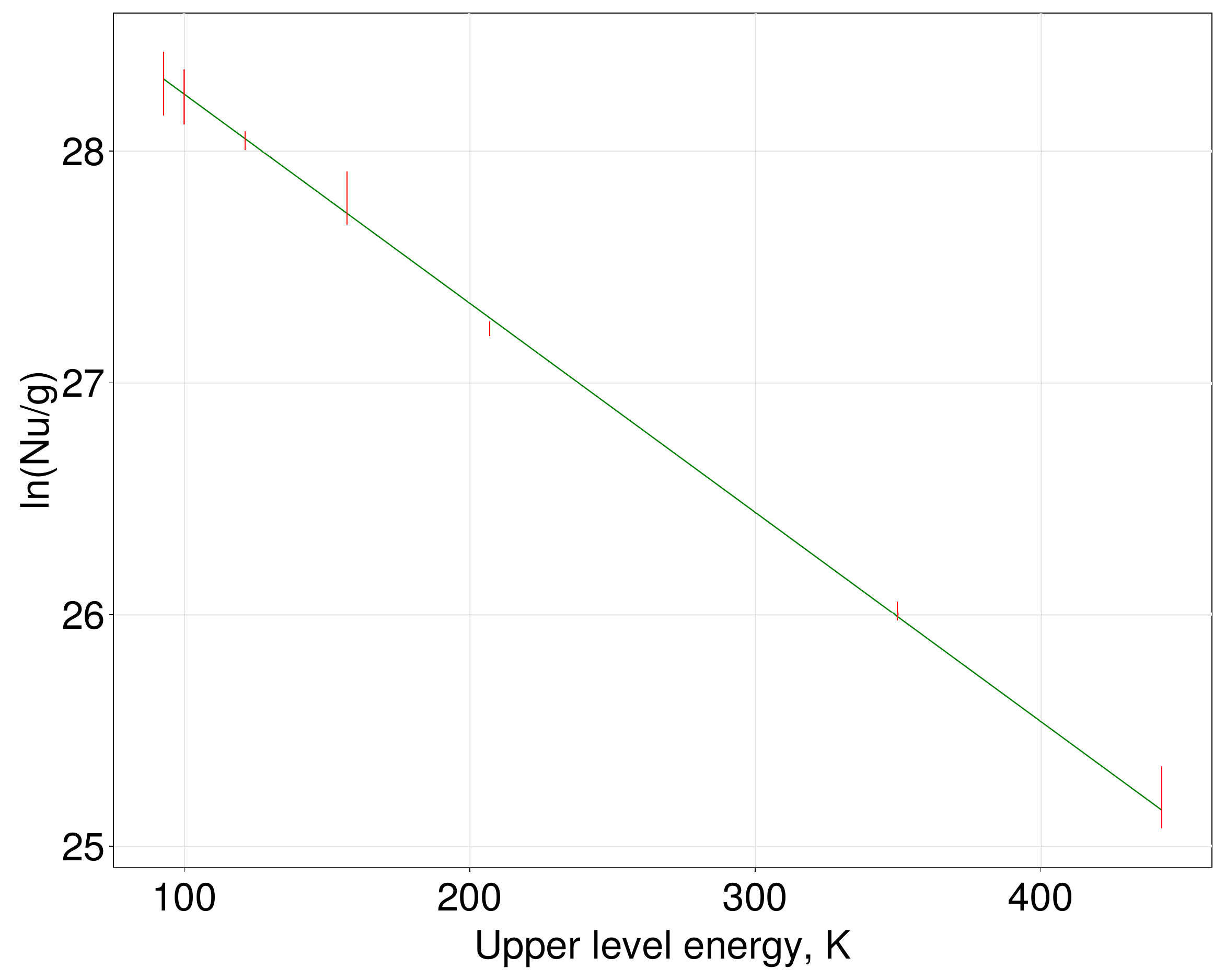}
\caption{Same as Fig.~\ref{fig:rot_pixel1} but towards pixel 2.}
\label{fig:rot_pixel2}
\end{figure}

\begin{figure}[tbp]
\centering
    \includegraphics[width=\textwidth]{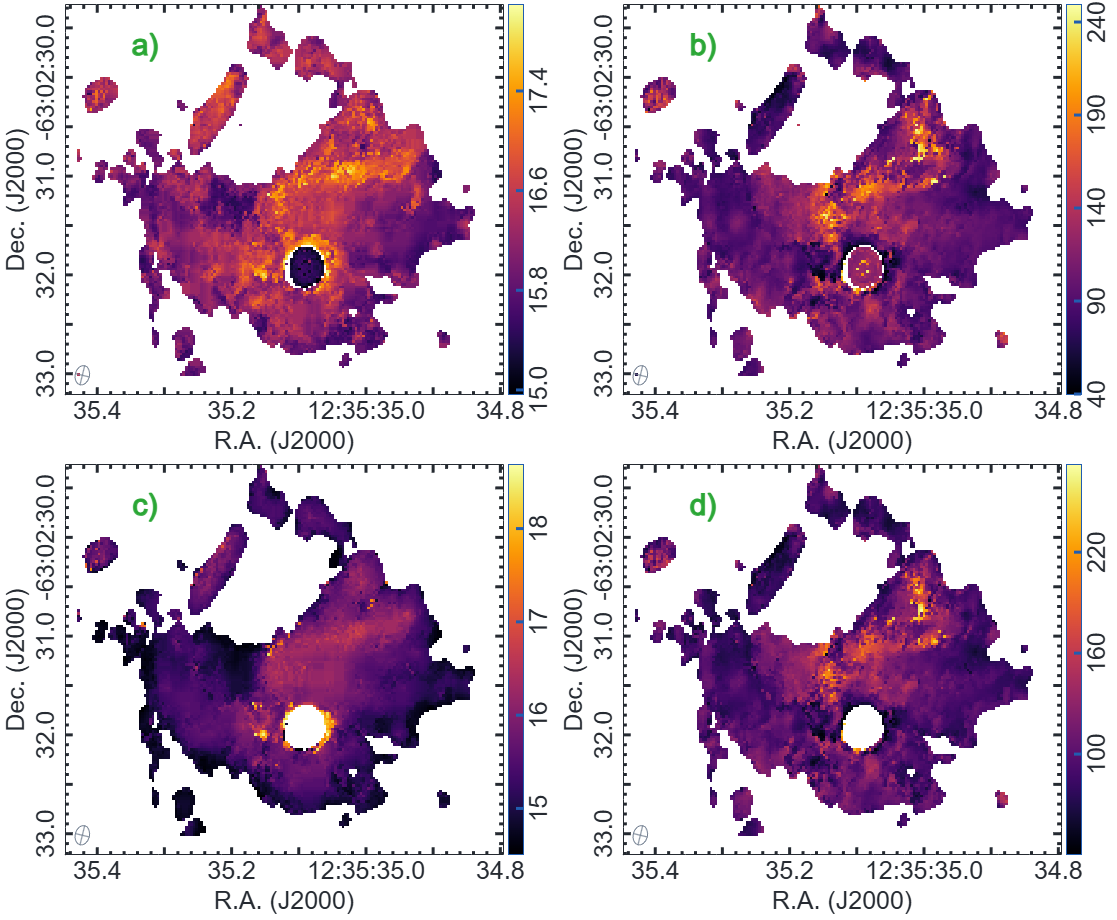}
\caption{Comparison of CH$_3$CN column densities and gas temperatures obtained with the LVG code and using rotational analysis. Panels a) and b) show column densities and gas temperatures, respectively, obtained with the LVG code. Panels c) and d) show column densities and gas temperatures estimated with rotational analysis. The colorbar in panels a) and c) denotes the logarithm of column density in cm$^{-2}$. The colorbar in panels b) and d) denote temperature in K. The ALMA beam is shown by the gray ellipse in the lower left corner.}
\label{fig:lvg_vs_rot}
\end{figure}

As an additional verification of the results obtained with the LVG code, we performed a rotational analysis based on the formalism described by \citet{1999ApJ...517..209G} taking into account the optical depth and filling factor. The partition function $Q=0.48597 T^{1.5929}$ used in the analysis was obtained by fitting the tabulated CDMS values. Observed integrated line intensities were fitted with theoretical ones using AffineInvariantMCMC. To aid the sampling convergence and speed up calculations, we applied Gaussian priors based on the CH$_3$CN column density, gas temperature, filling factor, and their errors obtained with the LVG code. With 16 walkers and 10,000 samples per walker, the split-$\hat{R} < 1.01$ convergence criterion was satisfied. Examples of rotational diagrams for pixels 1 and 2 are shown in Fig.~\ref{fig:rot_pixel1} and \ref{fig:rot_pixel2}, respectively. The resulting column densities and temperatures are in good agreement with the LVG-derived values, as illustrated in Table~\ref{table:lvg_vs_rot} and Fig.~\ref{fig:lvg_vs_rot}.

\begin{table}[htbp]
\caption{Comparison of parameters estimated with the LVG code and rotational analysis using CH$_3$CN lines for different pixels.}
\begin{tabular}{lcc}
\hline
Parameter & pixel 1 & pixel 2 \\ \hline
LVG $\log_{10}[N(\mathrm{CH_3CN})/\mathrm{cm}^{-2}]$& $16.8\pm0.4$ & $16.3\pm0.4$ \\
Rotational $\log_{10}[N(\mathrm{CH_3CN})/\mathrm{cm}^{-2}]$ & $16.3\pm1.1$ & $15.6\pm0.1$ \\
LVG temperature, K & $162\pm28$ & $107\pm11$ \\
Rotational temperature, K & $175\pm16$ & $111\pm8$ \\
LVG filling factor & $0.73\pm0.13$ & $0.9\pm0.1$ \\
Rotational filling factor & $0.6\pm0.1$ & $0.7\pm0.1$ \\
\hline
\end{tabular}
\label{table:lvg_vs_rot}
\end{table}

\clearpage
\bibliographystyle{aasjournalv7}
\bibliography{references}
\end{document}